\PassOptionsToPackage{unicode}{hyperref}
\PassOptionsToPackage{hyphens}{url}
\PassOptionsToPackage{dvipsnames,svgnames,x11names}{xcolor}
\documentclass[
  10pt,
  twocolumn]{article}
\usepackage{amsmath,amssymb}
\usepackage{iftex}
\ifPDFTeX
  \usepackage[T1]{fontenc}
  \usepackage[utf8]{inputenc}
  \usepackage{textcomp} 
\else 
  \usepackage{unicode-math} 
  \defaultfontfeatures{Scale=MatchLowercase}
  \defaultfontfeatures[\rmfamily]{Ligatures=TeX,Scale=1}
\fi
\usepackage{lmodern}
\ifPDFTeX\else
\fi
\IfFileExists{upquote.sty}{\usepackage{upquote}}{}
\IfFileExists{microtype.sty}{
  \usepackage[]{microtype}
  \UseMicrotypeSet[protrusion]{basicmath} 
}{}
\makeatletter
\@ifundefined{KOMAClassName}{
  \IfFileExists{parskip.sty}{%
    \usepackage{parskip}
  }{
    \setlength{\parindent}{0pt}
    \setlength{\parskip}{6pt plus 2pt minus 1pt}}
}{
  \KOMAoptions{parskip=half}}
\makeatother
\usepackage{xcolor}
\usepackage[margin=0.7in,columnsep=0.25in]{geometry}
\usepackage{longtable,booktabs,array}
\usepackage{calc} 
\usepackage{etoolbox}
\makeatletter
\patchcmd\longtable{\par}{\if@noskipsec\mbox{}\fi\par}{}{}
\makeatother
\IfFileExists{footnotehyper.sty}{\usepackage{footnotehyper}}{\usepackage{footnote}}
\makesavenoteenv{longtable}
\providecommand{\tightlist}{%
  \setlength{\itemsep}{0pt}\setlength{\parskip}{0pt}}
\usepackage{graphicx}
\usepackage{fvextra}
\DefineVerbatimEnvironment{verbatim}{Verbatim}{fontsize=\scriptsize,breaklines,breakanywhere}
\usepackage{newunicodechar}
\usepackage{pifont}
\ifPDFTeX\else
\fi
\newunicodechar{τ}{\ensuremath{\tau}}
\newunicodechar{≈}{\ensuremath{\approx}}
\newunicodechar{≤}{\ensuremath{\le}}
\newunicodechar{≥}{\ensuremath{\ge}}
\newunicodechar{✓}{{\ding{51}}}
\newunicodechar{✗}{{\ding{55}}}
\newunicodechar{▶}{{\ensuremath{\blacktriangleright}}}
\newunicodechar{^^^^2308}{\ensuremath{\lceil}}
\newunicodechar{^^^^2309}{\ensuremath{\rceil}}
\newunicodechar{^^^^2208}{\ensuremath{\in}}
\newunicodechar{①}{{\ding{172}}}
\newunicodechar{②}{{\ding{173}}}
\newunicodechar{③}{{\ding{174}}}
\newunicodechar{④}{{\ding{175}}}
\newunicodechar{⑤}{{\ding{176}}}
\newunicodechar{⑥}{{\ding{177}}}
\newunicodechar{⑦}{{\ding{178}}}
\newunicodechar{⑧}{{\ding{179}}}
\newunicodechar{⑨}{{\ding{180}}}
\usepackage{etoolbox}
\AtBeginEnvironment{longtable}{\small}
\renewcommand{\arraystretch}{1.15}
\usepackage{morefloats}
\usepackage{placeins}
\usepackage{needspace}

\newcommand{\PaperTableTitle}[1]{\par\begingroup\small\raggedright\noindent\textbf{#1}\par\endgroup\vskip4pt}
\usepackage{adjustbox}
\usepackage{framed}
\renewenvironment{quote}{\smallskip\MakeFramed{\advance\hsize-\width\FrameRestore}\noindent\ignorespaces}{\endMakeFramed\smallskip}
\usepackage{dblfloatfix}  
\newsavebox{\asciibox}
\ifLuaTeX
  \usepackage{selnolig}  
\fi
\IfFileExists{bookmark.sty}{\usepackage{bookmark}}{\usepackage{hyperref}}
\IfFileExists{xurl.sty}{\usepackage{xurl}}{} 
\hypersetup{
  pdftitle={Spec-MK: Fusing the Draft and Target Models of Speculative Decoding in One Persistent MegaKernel},
  pdfauthor={Wenxin Dong, Hui Xu, Mingqing Hu, Xuewu Jiao, Lin Liu},
  colorlinks=true,
  linkcolor={black},
  filecolor={Maroon},
  citecolor={Blue},
  urlcolor={blue},
  pdfcreator={LaTeX via pandoc}}

\title{Spec-MK: Fusing the Draft and Target Models of
Speculative Decoding in One Persistent MegaKernel}
\author{Wenxin Dong, Hui Xu, Mingqing Hu, Xuewu Jiao, Lin Liu\\{\normalsize Baidu Inc., Beijing, China}}
\date{}

\begin{document}
\maketitle

\hypertarget{abstract}{%
\section{Abstract}\label{abstract}}

Large language models in real-time online recommendation
must meet millisecond-scale end-to-end latency requirements.
Speculative decoding is a widely used way to reduce
per-token latency in this setting: a draft model proposes K
tokens, and a target model verifies them in one forward
pass. In the conventional speculative decoding flow of major
inference frameworks such as SGLang and vLLM, the next round
of drafting depends on the current verification result, so
the two stages run serially. Methods such as SSD overlap
drafting and verification but require the two models to run
on separate GPUs.

We present Spec-MK, which fuses the core computation of each
speculative step---target verification, acceptance
decisions, KV correction, and drafting---into one persistent
MegaKernel launch on a single GPU and overlaps drafting with
target verification. The method has three designs.
\textbf{Instruction pre-layout.} Only a few outcomes are
possible after verification. We pre-layout one skippable
fallback chain at the end of the queues and prepare the
next-step input packets in advance by stopping position. The
GPU decides which tokens to accept and whether to run the
fallback chain; the host reads the verdict and launches the
next MegaKernel. \textbf{Carving out windows and filling
them with slices.} We use the sweet-spot formula and related
criteria to narrow the target's SM allocation and free
contiguous windows, then partition draft operators into
slices sized for those windows. Placement prioritizes time
when the target is waiting on other SMs, accounting for
delay that subsequent operators can absorb. We select the
final operator widths and slice sizes by measuring the two
models running together. \textbf{Critical-path decoupling.}
We identify what the target is waiting for and remove delays
due to inserted work occupying SMs at the end of a window or
critical steps being assigned to the wrong SMs, bringing
scheduling overhead from the inserted work down to the noise
level.

Finally, on a single B200 (batch 1, chain drafting with K =
3, short context), with a single-layer EAGLE3 as the draft,
Spec-MK on the Qwen3-1.7B model fine-tuned for the ad-title
rewriting business achieves a 1.24×--1.28× speedup over
SGLang speculative decoding on the same GPU with the same
draft model and a 1.32×--1.51× speedup over vLLM across
different datasets; on the open-source Qwen3-1.7B, it
achieves a 1.28×--1.33× speedup over SGLang and a
1.52×--1.55× speedup over vLLM. In the same-build ablation
on the business dataset, the serial MK of the target and the
draft is 1.02× relative to SGLang; on top of this, fused
parallelism brings a 1.24× speedup, and the end-to-end
result is 1.27× relative to SGLang and 1.51× relative to
vLLM. The ablations show that instruction pre-layout and
window scheduling speed up all five workloads. On top of
those gains, preparing candidate chains in advance further
reduces latency on the high-hit-rate business workload,
whereas disabling candidate chains is faster on the four
public-benchmark workloads with lower hit rates.

\textbf{Keywords:} speculative decoding, persistent
MegaKernel, draft--target parallelism, low-latency inference

\hypertarget{introduction}{%
\section{1 Introduction}\label{introduction}}

Large language models have become widely used in search,
recommendation, and dialogue, but inference latency remains
a major bottleneck in industrial deployment. Speculative
decoding {[}1, 2{]} is a key technique for accelerating
decoding: a lightweight draft model proposes K tokens, and
the target verifies them in parallel in one forward pass,
reducing both the number of decoding steps and per-token
latency. EAGLE3 {[}3{]} uses intermediate-layer features
from the target as draft inputs and substantially increases
the mean acceptance length. To overlap drafting and
verification, methods such as SSD {[}7{]} deploy the draft
and target on two GPUs, but inter-GPU communication can
erode the gains in latency-sensitive settings. We therefore
aim to run the draft and target in parallel on a single GPU,
eliminating inter-GPU communication and reducing draft-side
overhead to provide another way to parallelize speculative
decoding in latency-sensitive applications.

We choose the MegaKernel as the foundation for fused
parallelism on a single GPU, but we face three core
challenges:

\begin{enumerate}
\tightlist
\item
  \textbf{Dynamic branches versus static instruction
  queues}: A MegaKernel's instruction layout must be fixed
  before launch. Yet whether a draft prediction hits,
  whether fallback drafting is needed, and where the next
  step starts cannot be determined until the current
  verification finishes, making it difficult to fix the
  execution path in advance.
\item
  \textbf{SM resource allocation and fusion interference}: A
  MegaKernel supports assigning streaming multiprocessors
  (SMs) to different tasks, but if the draft and target
  operators are fused improperly, it instead causes resource
  contention, and the gain falls below that of serial
  execution.
\item
  \textbf{Limited parallelism space due to the EAGLE3
  hidden-layer dependency}: Highly time-sensitive scenarios
  often use the lightweight and efficient EAGLE3 as the
  draft, but its drafting depends on the hidden-layer
  features of the target model; forcing earlier parallelism
  and weakening this dependency may reduce the quality of
  the draft predictions and the acceptance rate, which in
  turn cancels out the parallel speedup.
\end{enumerate}

To address these challenges, this paper presents
\textbf{Spec-MK}, a MegaKernel framework for running the
target and the draft in parallel on a single GPU, with three
core designs:

\begin{itemize}
\tightlist
\item
  \textbf{Instruction pre-layout (§4.1)}: Although the
  branch decision comes late, the number of valid outcomes
  in one step is finite. We pre-layout one skippable
  fallback chain at the end of the queues and prepare the
  next-step input packets by stopping position. The GPU
  decides within the kernel whether to run the fallback
  chain without waiting for a host decision. The host then
  reads the verdict, selects the corresponding packet, and
  launches the next MegaKernel.
\item
  \textbf{Window carving and slice filling (§4.2)}: We
  moderately shrink the number of SMs occupied by the target
  model to carve out idle time windows, and then split the
  draft operators into fine-grained slices and fill them
  into the windows.
\item
  \textbf{Critical-path decoupling (§4.3)}: To address the
  problem that, after the slices are filled into the
  windows, they can still block the critical path of the
  target, we eliminate epilogue placeholders and misplaced
  critical small steps according to ``what the target is
  waiting for'', and push the scheduling overhead caused by
  insertion down to the noise level.
\end{itemize}

On a single B200 (batch 1, chain drafting with K = 3, and a
single-layer EAGLE3 draft), Spec-MK consistently speeds up
both the business fine-tuned and open-source Qwen3-1.7B
models across five workloads over SGLang on the same GPU
with the same draft: 1.24×--1.28× on the business
model (1.32×--1.51× over vLLM) and
1.28×--1.33× on the open-source model
(1.52×--1.55× over vLLM). In the same-build
ablation on the business dataset, the serial MegaKernel
baseline achieves 1.02× over SGLang, and fused
parallelism supplies a further 1.24×:
1.09× from instruction pre-layout, 1.07×
from window creation and critical-path decoupling, and
1.06× from parallel candidate-chain drafting
(§5.3).

The rest of this paper is organized as follows: §2
introduces the background and related work; §3 describes the
overall architecture; §4 explains the three core methods and
the fusion workflow in detail; §5 presents the evaluation
and analysis; §6 concludes the paper.

\hypertarget{background-and-related-work}{%
\section{2 Background and Related
Work}\label{background-and-related-work}}

\hypertarget{megakernel}{%
\subsection{2.1 MegaKernel}\label{megakernel}}

A MegaKernel for LLM inference implements the entire forward
pass as one resident kernel with one thread block per SM.
Operators use counters to wait for their predecessors. All
thread blocks are resident simultaneously, making the
MegaKernel persistent. Running an entire computation in a
single resident kernel has been studied in graphics
rendering {[}18{]} and RNN inference {[}20{]}, with
persistent threads {[}19{]} providing the underlying
execution model.

Existing work falls into two classes. \textbf{Hand-written
MegaKernels}: Hazy Research first implemented the MLA in the
decode stage as a fused kernel (ThunderMLA) {[}21{]}, then
put the entire forward pass of Llama-1B into a low-latency
MegaKernel {[}5{]}, and later released a throughput-oriented
tensor-parallel Llama-70B MegaKernel that overlaps
computation, memory access, and communication on an H100
{[}22{]}; all three are built on ThunderKittens {[}4{]}.
\textbf{Compilers and runtimes}: MPK {[}10{]} lowers tensor
programs into SM-level task graphs, which are executed by an
in-kernel runtime; Event Tensor {[}6{]} uses a unified
dependency abstraction to support shape-dependent and
data-dependent dynamism. NanoFlow {[}16{]} and POD-Attention
{[}17{]} also co-schedule different work by SM within the
same device, but they target throughput and multiple
requests, not low-latency decoding of a single request.
There is also analytical work: after re-implementing the two
MegaKernels ThunderKittens and VDCores by splitting them
back into independent kernels, it found that judging the
room for overlap by whether a CTA is resident misjudges in
both directions {[}23{]}.

The execution model of this paper comes from Hazy Research's
low-latency MegaKernel {[}5{]}, and the implementation
iterates on our previous Ada-MK {[}11{]}. Before the launch,
the host splits each operator into several instructions and
puts them into the queue of each SM; an SM executes strictly
in order, without preemption. Instructions are synchronized
through global counters: when a producer finishes, it adds 1
to the counter, and the consumer spin-waits inside the
instruction until the counter reaches the required value.

Of these systems, only MPK supports speculative decoding
(EAGLE3), and each iteration runs target forward,
verification, and drafting serially. Drafting starts only
once the current target pass yields its argmax. Event Tensor
uses device-side dynamic scheduling to express
data-dependent branches and could express the dynamic choice
of a path after verification, but it does not address
speculative decoding itself. No prior work runs the draft
and target in parallel on a shared pool of SMs inside one
MegaKernel; this is what Spec-MK does.

\hypertarget{speculative-decoding}{%
\subsection{2.2 Speculative
Decoding}\label{speculative-decoding}}

\textbf{Basic approach.} Autoregressive decoding produces
only one token per step. At batch 1, each step must read all
the target model's weights from GPU memory, leaving most of
the GPU's compute capacity idle. Speculative decoding {[}1,
2{]} uses a small \textbf{draft model} to predict K tokens,
then verifies the K positions together in a single
\textbf{target model} forward pass. Losslessness here means
that the algorithm preserves the target model's decoding
rule. Under greedy decoding, we compare each draft token
with the target's highest-scoring token (argmax) and accept
the longest matching prefix. The result matches
token-by-token autoregressive decoding as long as the target
selects the same token for the same prefix, including when
scores tie. Under sampling, the correct acceptance rule and
correction sampling after rejection preserve the target's
output distribution; they do not require two independent
samples to be identical sequences. Different BF16
implementations can change the target's decisions by
changing the order of floating-point operations, so
token-for-token agreement with a reference implementation
must be evaluated separately (§4.4).

\textbf{Common approaches.} Draft sources fall into three
broad categories (Table 1):

\par\addvspace{5pt}\noindent\begin{minipage}{\columnwidth}\setlength{\parskip}{0pt}
\PaperTableTitle{Table 1: Three representative categories of draft
sources for speculative decoding}
{\footnotesize\setlength{\tabcolsep}{3pt}\setlength{\parskip}{0pt}\offinterlineskip
\noindent\begin{tabular}{@{}
  >{\raggedright\arraybackslash}p{\dimexpr(\columnwidth-4\tabcolsep)*2412/10000\relax}
  >{\raggedright\arraybackslash}p{\dimexpr(\columnwidth-4\tabcolsep)*2762/10000\relax}
  >{\raggedright\arraybackslash}p{\dimexpr(\columnwidth-4\tabcolsep)*4526/10000\relax}@{}}\toprule\noalign{}
\begin{minipage}[b]{\linewidth}\raggedright
Category
\end{minipage} & \begin{minipage}[b]{\linewidth}\raggedright
Approach
\end{minipage} & \begin{minipage}[b]{\linewidth}\raggedright
Representative work
\end{minipage} \\
\midrule\noalign{}
\end{tabular}\par\nointerlineskip
\nobreak
\noindent\begin{tabular}{@{}
  >{\raggedright\arraybackslash}p{\dimexpr(\columnwidth-4\tabcolsep)*2412/10000\relax}
  >{\raggedright\arraybackslash}p{\dimexpr(\columnwidth-4\tabcolsep)*2762/10000\relax}
  >{\raggedright\arraybackslash}p{\dimexpr(\columnwidth-4\tabcolsep)*4526/10000\relax}@{}}Independent draft model & Drafts with a small model from the
same family & {[}1, 2{]}; SpecInfer builds a candidate tree
from multiple small models {[}24{]} \\
\end{tabular}\par\nointerlineskip
\noindent\begin{tabular}{@{}
  >{\raggedright\arraybackslash}p{\dimexpr(\columnwidth-4\tabcolsep)*2412/10000\relax}
  >{\raggedright\arraybackslash}p{\dimexpr(\columnwidth-4\tabcolsep)*2762/10000\relax}
  >{\raggedright\arraybackslash}p{\dimexpr(\columnwidth-4\tabcolsep)*4526/10000\relax}@{}}Lightweight draft added to the target model & Reuses the
target's hidden states and trains only a very small draft
part & Medusa's multiple parallel decoding heads {[}25{]};
the EAGLE series {[}26, 27, 3{]}; the MTP module of
DeepSeek-V3 {[}28{]} \\
\end{tabular}\par\nointerlineskip
\noindent\begin{tabular}{@{}
  >{\raggedright\arraybackslash}p{\dimexpr(\columnwidth-4\tabcolsep)*2412/10000\relax}
  >{\raggedright\arraybackslash}p{\dimexpr(\columnwidth-4\tabcolsep)*2762/10000\relax}
  >{\raggedright\arraybackslash}p{\dimexpr(\columnwidth-4\tabcolsep)*4526/10000\relax}@{}}No draft training & Retrieves candidates from the prompt or
the already generated text & Prompt Lookup Decoding
{[}29{]}; Lookahead Decoding {[}30{]} \\ \\
\bottomrule
\end{tabular}\par\nointerlineskip
}
\end{minipage}\par\addvspace{6pt}

\textbf{Common concepts.} Suppose the confirmed text is
``The weather today is very'' and the draft proposes the
three tokens represented by ``nice, I'' (K = 3). The target
verifies these three positions in one forward pass.

\begin{itemize}
\tightlist
\item
  \textbf{K (draft length)} is the number of tokens in each
  draft sequence. This work uses chain verification: the
  target verifies only one sequence of length K (K = 3) per
  step. Tree verification instead verifies multiple branches
  in the same target forward pass.
\item
  \textbf{Stopping position and recovery token}: The
  stopping position s is the number of draft positions
  accepted in this step. There are K + 1 possibilities (s ∈
  \{0, 1, 2, 3\} here). At the first mismatch, the token
  produced by the target is the \textbf{recovery token} (for
  example, ``sunny'' if position 1 does not match). If all K
  draft tokens are accepted, the recovery token is the
  target's token at position K + 1 (for example, ``think'').
  The next step continues after the recovery token.
\item
  \textbf{Acceptance length}: the number of tokens actually
  produced at each step. It equals the number of accepted
  draft tokens plus 1 (the recovery token) and is between 1
  and K + 1. Time per token = time per step ÷ acceptance
  length.
\item
  \textbf{EAGLE3 draft}: a 1-layer decoder, preceded by
  fc\_proj and embed and followed by lm\_head. fc\_proj
  compresses the hidden states of 3 target layers into the
  draft's input features; by default layers 2, L/2, and L−3
  are used. Qwen3-1.7B has 28 layers in total, so layers 2,
  14, and 25 are used. During training, the draft is made to
  keep predicting further on top of its own outputs
  (training-time test), so that it adapts to the situation
  at inference where positions further along cannot obtain
  target features {[}3{]}.
\item
  glue: The draft has real features only for
  positions the target has already processed; for positions
  it predicts further ahead, it must substitute its own
  outputs. After verification, the draft runs another
  forward pass using the real features at the accepted
  positions to correct its KV cache and hidden states. We
  call this forward pass glue. It does not produce
  tokens.
\item
  \textbf{Candidate chain, hit, and fallback chain}:
  Following the design of SSD {[}7{]}, before the
  verification result is available, the draft first drafts
  one \textbf{candidate chain} for each stop position (4 in
  total when K = 3), and the recovery token of each chain is
  the draft's own prediction; when the stop position and the
  recovery token given by the verdict match one of them, it
  is called a \textbf{hit}, and this candidate chain is used
  directly as the next step's draft; on a miss, after the
  verdict, a \textbf{fallback chain} is drafted again
  starting from the recovery token.
\end{itemize}

Within one step, the target verifies one current sequence,
and the draft prepares one candidate chain for the next step
for each of the K + 1 possible stopping positions. For K =
3, the draft runs 1 glue pass and then uses 3 steps to
generate 4 candidate chains in parallel, producing 1 token
per chain per step. On a hit, the next step verifies only
the selected chain. On a miss, all 4 candidate chains are
discarded, and the next step verifies only the newly
generated fallback chain.

\textbf{Overlapping drafting and verification.} In
conventional speculative decoding, each stage waits for the
other, so drafting and verification run serially. Table 2
compares prior work on overlapping the stages and related
MegaKernel work:

\begin{table*}[!tbp]\centering\footnotesize\setlength{\tabcolsep}{3pt}
\PaperTableTitle{Table 2: Prior work on overlapping drafting and
verification, and related MegaKernel work}
\begin{tabular}{@{}
  >{\raggedright\arraybackslash}p{\dimexpr(\textwidth-6\tabcolsep)*1579/10000\relax}
  >{\raggedright\arraybackslash}p{\dimexpr(\textwidth-6\tabcolsep)*5552/10000\relax}
  >{\raggedright\arraybackslash}p{\dimexpr(\textwidth-6\tabcolsep)*1537/10000\relax}
  >{\raggedright\arraybackslash}p{\dimexpr(\textwidth-6\tabcolsep)*1031/10000\relax}@{}}\toprule\noalign{}
\begin{minipage}[b]{\linewidth}\raggedright
Work
\end{minipage} & \begin{minipage}[b]{\linewidth}\raggedright
How they overlap
\end{minipage} & \begin{minipage}[b]{\linewidth}\raggedright
Draft used in the measurements
\end{minipage} & \begin{minipage}[b]{\linewidth}\raggedright
Where the verdict is made
\end{minipage} \\
\midrule\noalign{}
PEARL {[}31{]} & Verifies the first draft token ahead of
time while drafting, and keeps drafting the later tokens
during verification & Independent small model & --- \\
SSD / Saguaro {[}7{]} & The draft exclusively occupies
another GPU; during verification, it pre-drafts candidate
chains for the few most likely outcomes, which are used
directly on a hit & Independent small model (Llama-3.2-1B,
Qwen3-0.6B) & Host \\
SwiftSpec {[}8{]} & Assigns the draft and the target to
different GPUs and runs them asynchronously & Independent
small model & Host \\
Conjugate Compilation {[}9{]} & Uses multiple streams on a
single GPU to overlap the drafting of batch b+1 with the
verification of batch b, and jointly optimizes the joint
execution of the two models with interleaved kernels & --- &
Between rounds, outside the kernel \\
MPK {[}10{]} & No overlap: target forward → verification →
drafting, serially within one MegaKernel & EAGLE3 & Within
the kernel \\
\bottomrule
\end{tabular}
\end{table*}

To our knowledge, prior work on overlap evaluates
independent draft models. An independent draft needs only
confirmed tokens and loses no input information by drafting
ahead. An EAGLE3 draft also reads hidden states from target
layers 2, 14, and 25. These features are not yet available
when drafting ahead, so the draft must substitute its own
outputs. SSD discusses this issue in its appendix on
combining SSD with EAGLE3 but does not report measurements
for the combination {[}7{]}.

\textbf{Where Spec-MK fits.} On one GPU, Spec-MK runs
drafting and target verification for the same request on
different SMs in parallel inside one MegaKernel. The GPU
makes the acceptance decision and decides whether to run the
fallback chain; the host launches the next MegaKernel.

\hypertarget{spec-mk-overview}{%
\section{3 Spec-MK Overview}\label{spec-mk-overview}}

Spec-MK fuses the core computation of each speculative step
into one MegaKernel launch (Figure 1): target verification,
acceptance decisions, draft KV cache correction (glue), and
drafting. ``One'' counts only the MegaKernel launches needed
to execute that computation, not auxiliary operations that
prepare the next step's inputs. The target's 28 transformer
layers and lm\_head run on fixed SM ranges. Glue and
candidate-chain drafting are sliced and placed in the idle
windows of each target layer. The kernel decides which
tokens to accept and whether a candidate hits. After reading
the verdict, a gate instruction decides whether to run the
fallback drafting queued at each SM's tail: on a miss, the
fallback runs in the same launch; on a hit, it is rewritten
as no-ops. While step N runs, the host prepares multiple
input packets for step N+1 and chooses one once the verdict
is ready.

\begin{figure*}[tb]\centering\includegraphics[width=\textwidth,height=0.46\textheight,keepaspectratio]{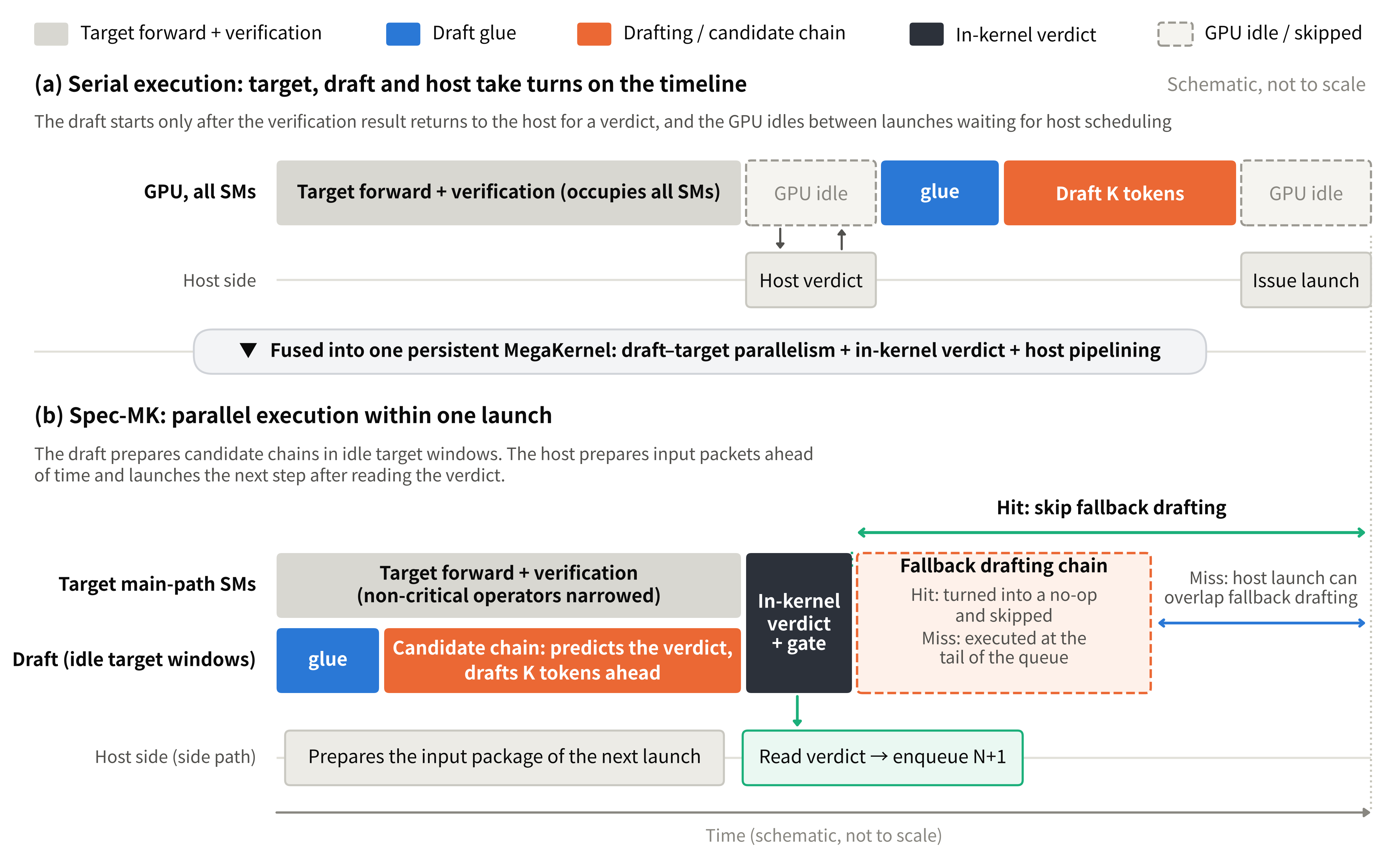}\par\vskip5pt
\begin{minipage}{\textwidth}\small\noindent\textbf{Figure 1: Spec-MK overall architecture: serial versus parallel (schematic, not to scale)}\par\smallskip\noindent

(a) Serial execution: the target forward pass and
verification, glue, and drafting occupy all SMs in turn. The
GPU also waits for the host to make a decision and issue the
next launch. (b) Spec-MK: every step runs glue and candidate
drafting, both overlapping target verification. On a hit, it
reuses the corresponding candidate chain and skips fallback
drafting. On a miss, the fallback chain runs at the end of
the queues. Neither outcome requires a further serial glue
pass after verification. The host prepares the input packets
ahead of time and launches the next MegaKernel after reading
the GPU's verdict.

\end{minipage}\end{figure*}

\enlargethispage{2pt}
The draft-side work in a launch has cross-step dependencies.
Glue placed in the windows processes tokens accepted in the
previous step: the previous launch has already computed
their real features, so glue does not wait for the current
target forward pass. Glue also runs over the draft tokens to
be verified in the current step, using the draft's own
outputs as feature substitutes at those positions. Candidate
chains start from the corresponding outputs and are drafted
before the verdict. A miss requires no additional glue pass:
the gate writes the starting state for the fallback chain
directly from the recovery token and the real target
features at the stopping position, both computed by the
current target forward pass. Spec-MK does not fuse multiple
steps into a loop inside one kernel. Parameters such as the
next step's KV positions depend on the current verdict, so
the host still launches a MegaKernel for each step. On a
miss, the cost of the host issuing the next launch can
overlap the current step's fallback drafting; on a hit,
there is no fallback chain at the queue tail to hide this
cost.

\hypertarget{core-methods}{%
\section{4 Core Methods}\label{core-methods}}

\hypertarget{instruction-pre-layout-and-in-kernel-verdict-one-megakernel-launch-for-the-core-computation-of-a-step}{%
\subsection{4.1 Instruction pre-layout and in-kernel
verdict: one MegaKernel launch for the core computation of a
step}\label{instruction-pre-layout-and-in-kernel-verdict-one-megakernel-launch-for-the-core-computation-of-a-step}}

\textbf{Problem:} Each SM executes a prewritten instruction
queue. In speculative decoding, however, which result to
verify next, whether to run fallback drafting, and where to
resume are known only near the end of the current
computation. If branch decisions are made on the host, each
step must first read the verification result back to the
host, determine which branch to take, then construct and
issue the next launch. The GPU remains idle until this host
work completes.

\textbf{Idea:} The outcomes of a step are finite and can be
prepared in advance without laying out a separate
instruction queue for each. The path depends only on whether
the candidate hits and where verification stops. For K = 3,
there are 4 stopping positions, each with or without
fallback, for at most 2×(K+1) = 8 combinations. The
in-kernel gate reads the verdict and decides whether to run
the fallback chain; the position at which to resume only
changes input values. The GPU fills fields in the next-step
input packet, such as the root token and KV base address,
based on the verdict. These fields can be written by the
gate or by a separate small kernel. The latter only prepares
inputs for the next step; it does not make the current
step's acceptance decision or run fallback drafting. Branch
selection therefore needs neither a runtime scheduler such
as Event Tensor {[}6{]} nor a decision sent back by the
host.

\textbf{Implementation:} The last lm\_head instruction to
finish computes the verdict as part of its writeback. Both
the in-kernel gate and the host can read the verdict without
waiting for the kernel to finish. On the GPU, the fallback
chain is queued last on each SM and uses separate
synchronization counters; no instruction outside the chain
waits on it. On a hit, the SM's instruction controller
rewrites fallback instructions to no-ops at fetch time. All
warps see the same instruction, and the entire chain is
skipped. The host prepares one input packet for each
stopping position, polls for the verdict written by the GPU
to host-mapped memory, then selects the corresponding packet
and launches the next MegaKernel. The host neither computes
the acceptance length nor controls the fallback chain of the
current step.

\hypertarget{carving-out-windows-and-filling-them-with-slices-running-the-draft-model-and-the-target-model-in-parallel}{%
\subsection{4.2 Carving out windows and filling them with
slices: running the draft model and the target model in
parallel}\label{carving-out-windows-and-filling-them-with-slices-running-the-draft-model-and-the-target-model-in-parallel}}

\hypertarget{step-one-narrowing-the-target-model-to-carve-out-windows}{%
\subsubsection{4.2.1 Step one: narrowing the target model to
carve out
windows}\label{step-one-narrowing-the-target-model-to-carve-out-windows}}

We narrow selected target operators to free contiguous
groups of SMs that wait for other SMs (see §4.2.3 for the
criterion). There is a trade-off: narrowing some operators
has little cost (QKV and lm\_head are equally fast on 148
and 128 SMs), whereas narrowing others slows the target
itself (qk\_rms narrows to 8 SMs; DownProj narrows to 108
SMs, 36 for each of 3 reduction segments). The whole step is
faster if the resulting windows save more time on the draft
side.

We first use the \textbf{sweet-spot formula} to bound the
candidate widths. For an operator with W weight blocks (16
output channels per block) assigned to N SMs, the model
assumes that the SM with the most blocks largely determines
completion time: T(N) ≈ fixed overhead + f(⌈W/N⌉), with T(N)
no less than total weight bytes divided by memory bandwidth.
Here f(x) is the time for one SM to process x consecutive
blocks; it grows approximately linearly in x and is
calibrated for the model. As N grows, ⌈W/N⌉ falls in steps.
Adding SMs within the same step does not reduce the maximum
per-SM workload. The left edge of each step is therefore a
candidate sweet spot, not a guaranteed runtime minimum. For
example, when QKV's 256 blocks are distributed over 128--148
SMs, the busiest SM always processes 2 blocks, and 128 is
the left edge. The formula only narrows the candidate range;
the final width is chosen by measuring the full step with
the two models running together (§4.2.4). For instance,
UpGate is faster at greater widths in our measurements, so
the formula cannot replace the measured runtime ranking.

After narrowing, each layer has three kinds of windows at
fixed positions (Figure 2):

\begin{figure*}[tb]\centering\includegraphics[width=.98\textwidth,height=0.46\textheight,keepaspectratio]{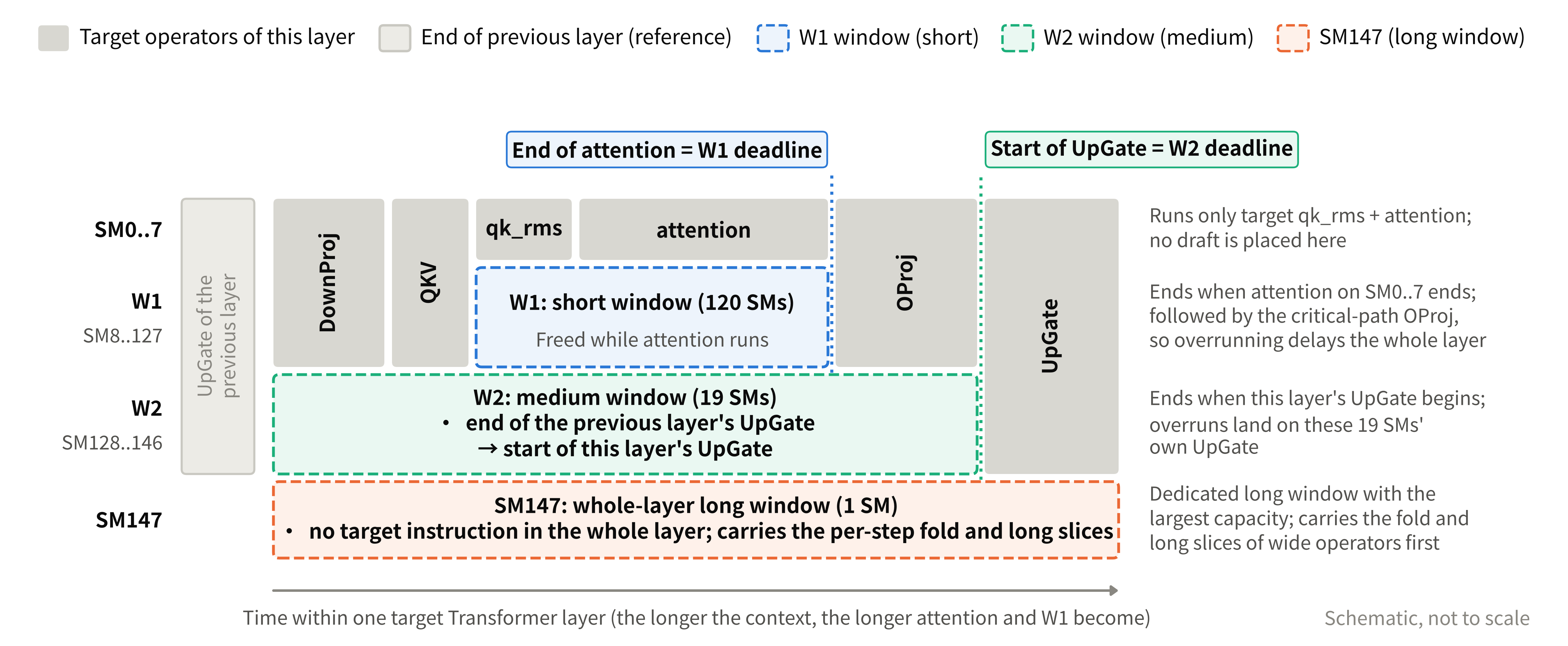}\par\vskip5pt
\begin{minipage}{\textwidth}\small\noindent\textbf{Figure 2: The three kinds of windows in one target layer (schematic, not to scale)}\par\smallskip\noindent

The dashed boxes show the windows available to draft slices.
W1 (SM8..127, short window) opens during target attention
and ends when attention finishes on SM0..7. OProj follows
immediately on the critical path, with no downstream slack
to absorb an overrun. W2 (SM128..146, medium window) runs
from the end of the previous layer's UpGate to the start of
this layer's UpGate. An overrun first delays UpGate on those
19 SMs. They do not run QKV, OProj, or DownProj in this
layer and receive fewer UpGate blocks than SM0..89 (2 versus
3). Provided that the delay does not exceed this slack,
those SMs still finish UpGate no later than the last SM and
do not delay the layer. SM147 (whole-layer long window) runs
no target instruction in the entire layer and handles each
draft step's fold (merging the SMs' partial top-K results
into draft tokens) and long slices of wide operators. Longer
contexts increase target attention time, extending W1.

\end{minipage}\end{figure*}

The windows also depend on two conditions: few KV heads and
a short context. Splitting KV across multiple SMs (cross-SM
split-KV) takes up W1: with a short context, enabling it
slows co-execution; only with a long context does the
benefit it brings exceed the cost of occupying the window,
and then the windows need to be re-measured with the new
operator widths.

\hypertarget{step-two-slicing-the-draft-according-to-the-windows}{%
\subsubsection{4.2.2 Step two: slicing the draft according
to the
windows}\label{step-two-slicing-the-draft-according-to-the-windows}}

We first define four terms: a \textbf{cell} is the idle time
of an SM in a certain layer and a certain kind of window; a
\textbf{block} is the smallest placement unit, cut along the
output channels (16 output channels per block, the smallest
granularity a single instruction can carry) --- there is no
data dependency between different blocks, so they can be
assigned to any SM, and blocks are cut along the output
dimension precisely for this freedom; a \textbf{segment} is
the unit obtained by cutting the reduction dimension into
pieces of 2048; the partial sums of the several segments of
the same block must be added, so they have to stay in the
same cell (rule ③ in §4.2.3); a \textbf{slice} is one
instruction placed into a cell, carrying several blocks.

Each slice pays a fixed cost independent of its block count
(fetching activations and RMS), then incurs additional
computation for each block. Let a denote the fixed cost and
b the per-block increment. Slice time is approximately t = a
+ b × block count (t, a, and b in µs). With one segment, a
cell of capacity c (µs) holds approximately (c − a)/b
blocks. Segments of the same block must occupy the same cell
(rule ③ in §4.2.3); with S segments, each gets capacity c/S,
so its slice can hold approximately (c/S − a)/b blocks. A
larger cell, a lower per-block cost, or fewer segments allow
more blocks per slice. For example, glue QKV blocks are
expensive, so each W1 slice holds only 1 block. lm\_head
blocks are cheaper, so a slice on SM147 can hold 8--19
blocks. A slice should contain as many blocks as will fit.
Overrunning the local window first delays the subsequent
instructions on that SM. W1's successor is on the critical
path, while W2's successor has slack to absorb some delay
(§4.2.1). Cutting slices too finely repeats the fixed cost.
Each segment of a block is a separate slice (slices 1--3 in
the same cell on Figure 3's timeline are the three segments
of blocks b0--b2) and pays that cost once. The reduction
dimension fixes the segment count, so filling slices with
more blocks is important for amortizing the cost.

\begin{figure*}[tb]\centering\includegraphics[width=0.98\textwidth,height=0.46\textheight,keepaspectratio]{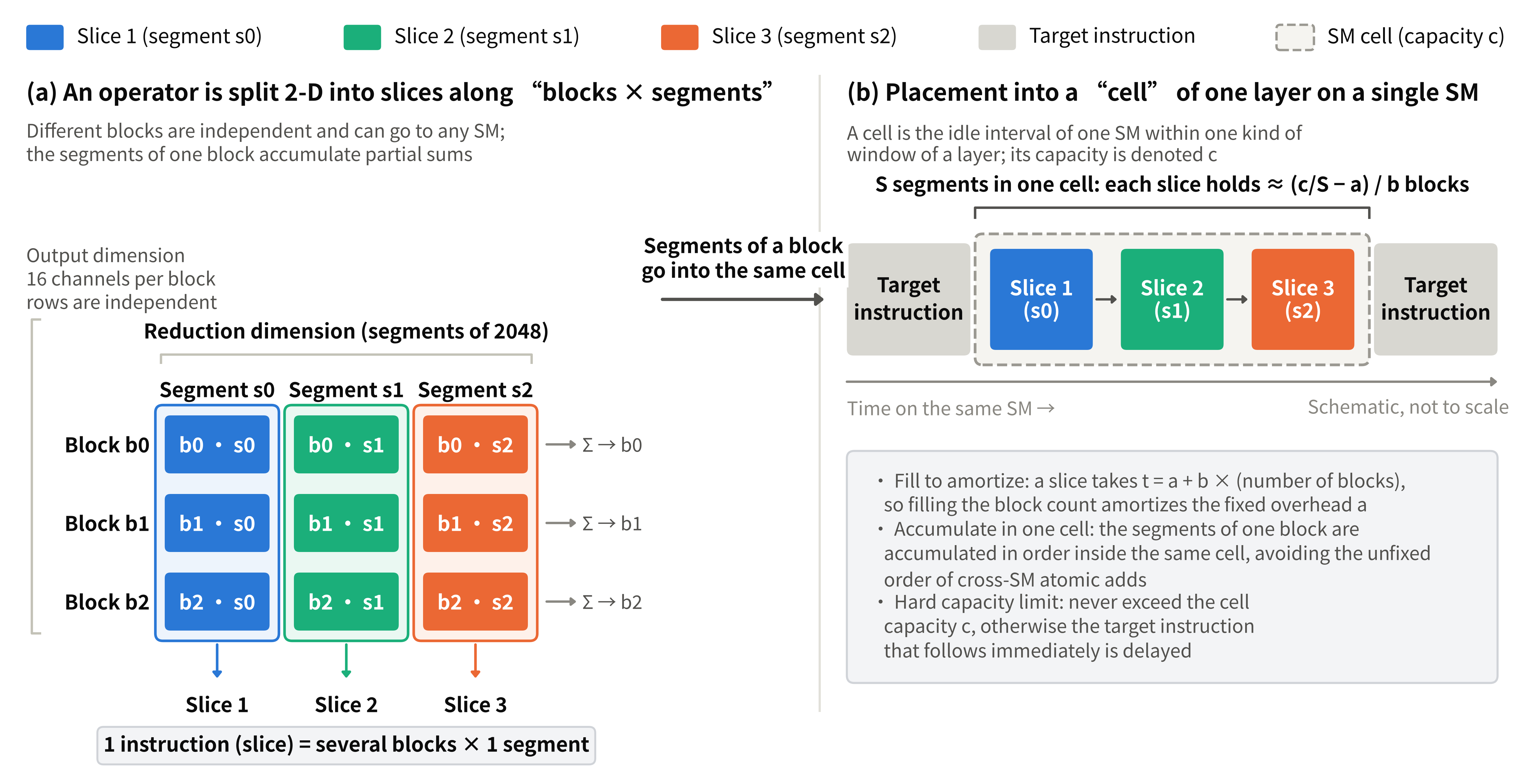}\par\vskip5pt
\begin{minipage}{\textwidth}\small\noindent\textbf{Figure 3: Four placement terms: the two-dimensional block × segment grid, slices and cells (schematic, not to scale)}\par\smallskip\noindent

(a) A single draft operator is cut along the output
dimension into \textbf{blocks} of 16 channels (different
blocks do not depend on one another and can be assigned to
any SM), and along the reduction dimension into
\textbf{segments} of 2048 (the segments of the same block
accumulate partial sums); one instruction (a \textbf{slice})
carries several blocks and one segment. (b) The segments of
the same block must be placed into the same \textbf{cell}
(capacity c) of one layer on a single SM and accumulated in
order, so as to avoid cross-SM atomic additions, and the
number of blocks should be filled as much as possible
without exceeding the cell capacity, so as to amortize the
fixed overhead.

\end{minipage}\end{figure*}

\hypertarget{step-three-inserting-into-idle-gaps-placement-cell-by-cell}{%
\subsubsection{4.2.3 Step three: inserting into idle gaps
(placement cell by
cell)}\label{step-three-inserting-into-idle-gaps-placement-cell-by-cell}}

\textbf{Insertion criterion: identify who ends the wait,
then check downstream slack.}

At several points in a layer, some SMs appear idle. For
example, during attention only SM0..7 work, while the other
140 SMs spin on the attention counter. Some SMs also wait at
synchronization points after OProj and UpGate. Not all of
these waits can be used for inserted work. We test this by
inserting a probe instruction that burns cycles without
accessing memory and varying only its placement (Table 3):

\par\addvspace{5pt}\noindent\begin{minipage}{\columnwidth}\setlength{\parskip}{0pt}
\PaperTableTitle{Table 3: Probe results at different insertion
points}
{\footnotesize\setlength{\tabcolsep}{3pt}\setlength{\parskip}{0pt}\offinterlineskip
\noindent\begin{tabular}{@{}
  >{\raggedright\arraybackslash}p{\dimexpr(\columnwidth-6\tabcolsep)*3167/10000\relax}
  >{\raggedright\arraybackslash}p{\dimexpr(\columnwidth-6\tabcolsep)*1782/10000\relax}
  >{\raggedright\arraybackslash}p{\dimexpr(\columnwidth-6\tabcolsep)*1584/10000\relax}
  >{\raggedright\arraybackslash}p{\dimexpr(\columnwidth-6\tabcolsep)*3167/10000\relax}@{}}\toprule\noalign{}
\begin{minipage}[b]{\linewidth}\raggedright
Probe position
\end{minipage} & \begin{minipage}[b]{\linewidth}\raggedright
Who ends the wait
\end{minipage} & \begin{minipage}[b]{\linewidth}\raggedright
Change in one launch
\end{minipage} & \begin{minipage}[b]{\linewidth}\raggedright
Interpretation
\end{minipage} \\
\midrule\noalign{}
\end{tabular}\par\nointerlineskip
\nobreak
\noindent\begin{tabular}{@{}
  >{\raggedright\arraybackslash}p{\dimexpr(\columnwidth-6\tabcolsep)*3167/10000\relax}
  >{\raggedright\arraybackslash}p{\dimexpr(\columnwidth-6\tabcolsep)*1782/10000\relax}
  >{\raggedright\arraybackslash}p{\dimexpr(\columnwidth-6\tabcolsep)*1584/10000\relax}
  >{\raggedright\arraybackslash}p{\dimexpr(\columnwidth-6\tabcolsep)*3167/10000\relax}@{}}attention stage (SM8..147) & attention on SM0..7, which do
not run the probe & ≈ 0 & The inserted probe is fully
absorbed by this wait \\
\end{tabular}\par\nointerlineskip
\noindent\begin{tabular}{@{}
  >{\raggedright\arraybackslash}p{\dimexpr(\columnwidth-6\tabcolsep)*3167/10000\relax}
  >{\raggedright\arraybackslash}p{\dimexpr(\columnwidth-6\tabcolsep)*1782/10000\relax}
  >{\raggedright\arraybackslash}p{\dimexpr(\columnwidth-6\tabcolsep)*1584/10000\relax}
  >{\raggedright\arraybackslash}p{\dimexpr(\columnwidth-6\tabcolsep)*3167/10000\relax}@{}}After OProj & The SM that inserts the probe itself & ≈ the
duration of one probe segment & E = R: the probe lengthens
the critical path one to one \\
\end{tabular}\par\nointerlineskip
\noindent\begin{tabular}{@{}
  >{\raggedright\arraybackslash}p{\dimexpr(\columnwidth-6\tabcolsep)*3167/10000\relax}
  >{\raggedright\arraybackslash}p{\dimexpr(\columnwidth-6\tabcolsep)*1782/10000\relax}
  >{\raggedright\arraybackslash}p{\dimexpr(\columnwidth-6\tabcolsep)*1584/10000\relax}
  >{\raggedright\arraybackslash}p{\dimexpr(\columnwidth-6\tabcolsep)*3167/10000\relax}@{}}After UpGate (the SM running the probe is responsible for
ending the wait) & The SM running the probe & ≈ the duration
of one probe & The probe delays the completion signal that
successor instructions wait for \\ \\
\bottomrule
\end{tabular}\par\nointerlineskip
}
\end{minipage}\par\addvspace{6pt}

In Table 3, the probe does the same work in each placement.
What changes is whether it delays the signals that end the
wait. Let E be the set of SMs that emit these signals and R
the set of SMs that receive the inserted work. For now we
consider only delays from instruction queueing, not
interference from shared memory resources (§4.3).

\begin{quote}
\textbf{Local waits and critical-path slack.} If E and R are
disjoint and the inserted work does not block E, R can
execute that work while waiting for E. Any overrun delays
the successor instructions on R. Only after the downstream
slack is exhausted does any remaining delay extend the whole
step.
\end{quote}

\begin{figure*}[tb]\centering\includegraphics[width=.95\textwidth,height=0.46\textheight,keepaspectratio]{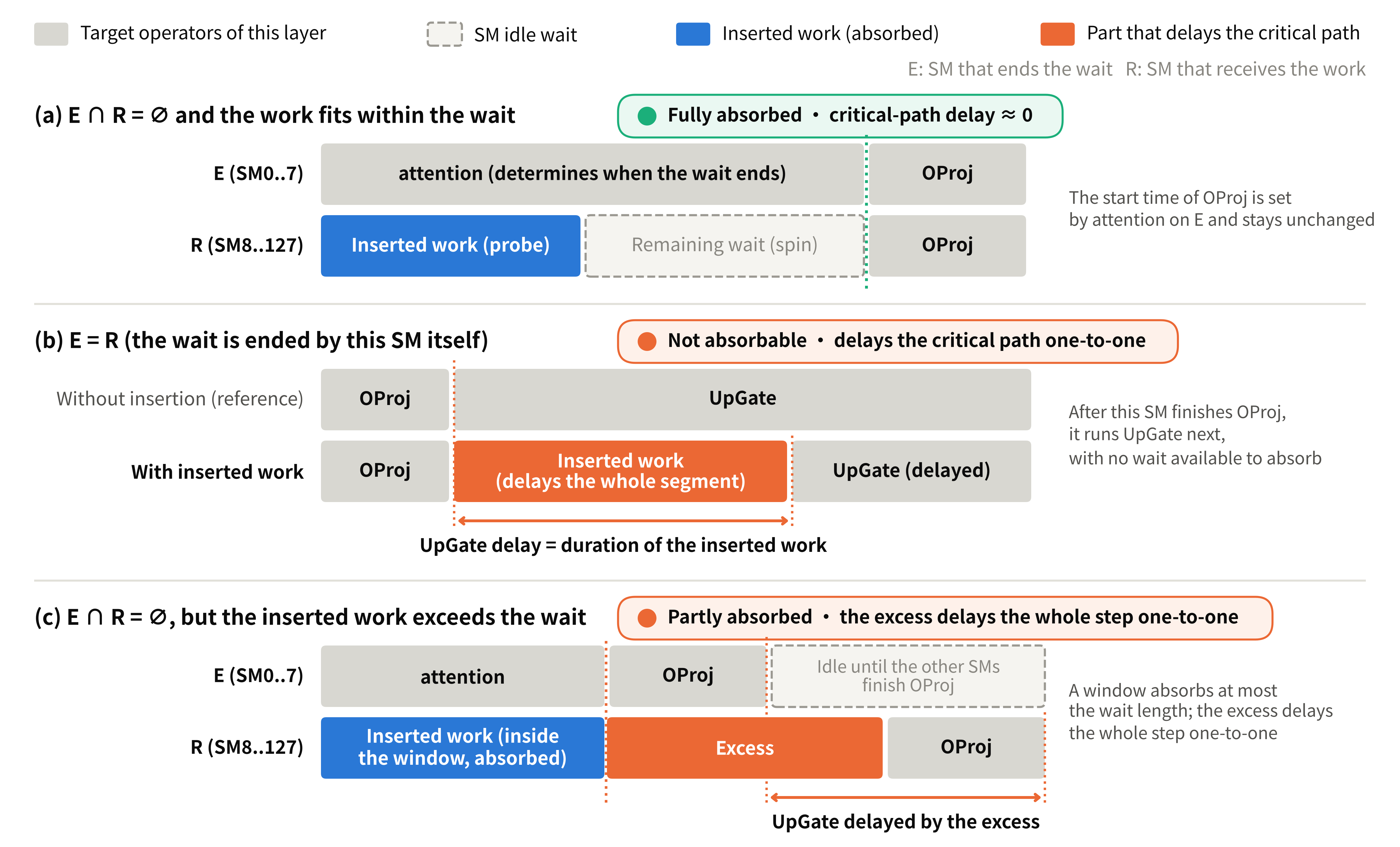}\par\vskip5pt
\begin{minipage}{\textwidth}\small\noindent\textbf{Figure 4: Criterion: look at who ends the wait}\par\smallskip\noindent

E is the set of SMs that end the wait, and R is the set that
receive the inserted work. Blue marks probe time absorbed by
the wait window; orange marks delay that reaches the
critical path. (a) E and R are disjoint, and the probe
finishes before attention ends, so OProj is not delayed. (b)
E = R. The probe is queued before the instruction that emits
the completion signal, delaying the subsequent UpGate. (c)
In W1, E and R are disjoint, but the subsequent OProj has no
extra slack. The whole step is delayed by the amount that
the probe overruns the wait window.

\end{minipage}\end{figure*}

W2 is different: even if one SM starts UpGate late, the
layer is not delayed as long as that SM finishes by the time
the other SMs finish. This uses the float in critical-path
scheduling {[}12{]}: the time by which a task can be delayed
without delaying overall completion. Narrowing in §4.2.1
makes contiguous waits that meet the criterion available in
the default schedule (\textbf{creating windows}). An
unsliced draft instruction typically takes longer than the
window, so §4.2.2 partitions draft work into slices that
fit.

The placer groups slices of the same operator within one
draft step and places them cell by cell in inter-group
dependency order. Each layer's queues have two fixed
\textbf{insertion points}. The first is before OProj and
uses W1 on SM8..127. The second is anchored at the end of
this layer's UpGate and uses W2 on SM128..146 leading into
the next layer and the long window on SM147. There is also a
tail window at the end of the kernel.

Both cases are described as ``after UpGate,'' but in Table 3
the SM running the probe also has to emit the signal that
ends the wait; inserting the probe delays that signal. In
actual placement, after completing this layer's UpGate,
SM128..146 do not run the next layer's QKV, OProj, or
DownProj and can run draft slices before the next UpGate.
SM147 has no target instructions for the entire layer.
Available time depends on the subsequent work and
synchronization dependencies of each SM. Table 4 gives the
placement rules.

\begin{table*}[tbp]\centering\setlength{\parskip}{0pt}
\PaperTableTitle{Table 4: Five rules for placing slices}
\nobreak
{\fontsize{8pt}{9.0pt}\selectfont\renewcommand{\arraystretch}{1.0}\setlength{\tabcolsep}{3pt}\setlength{\parskip}{0pt}\offinterlineskip
\noindent\begin{tabular}{@{}
  >{\raggedright\arraybackslash}p{\dimexpr(\textwidth-4\tabcolsep)*2100/10000\relax}
  >{\raggedright\arraybackslash}p{\dimexpr(\textwidth-4\tabcolsep)*6650/10000\relax}
  >{\raggedright\arraybackslash}p{\dimexpr(\textwidth-4\tabcolsep)*950/10000\relax}@{}}\toprule\noalign{}
\begin{minipage}[b]{\linewidth}\raggedright
Rule
\end{minipage} & \begin{minipage}[b]{\linewidth}\raggedright
Content
\end{minipage} & \begin{minipage}[b]{\linewidth}\raggedright
Category
\end{minipage} \\
\midrule\noalign{}

① Dependency-chain order & Consumers must not read until the
producers they depend on have written the data. By default,
place a group after the last insertion point used by the
previous group. Sharing an insertion point does not itself
guarantee execution order across SMs & correctness \\

② Wide operators fill a whole layer & A
matrix-multiplication group fills the 140 cells of a layer
in ascending SM order, continuing into the next layer if one
layer is not enough, so that the group ends as early as
possible & our choice \\

③ Reduction segments of a block share one cell & The
segments of the same block must go into the same cell and
accumulate in queue order; across SMs they would become bf16
atomic adds with an unfixed accumulation order &
correctness \\

④ Small groups take W2 first & Small groups fixed by head or
row (qk\_rms, attention, verdict, etc.) use W2 first,
because W2 has slack to absorb a small overrun (§4.2.1),
while W1 is immediately followed by the critical path & our
choice \\

⑤ Small groups share an insertion point & To conserve the
limited insertion points (28 layers × 2 + tail window = 57),
a structurally fixed small group may share an insertion
point with the following group if it satisfies rule ①:
same-SM instruction order or explicit synchronization
enforces every dependency, without creating cyclic waits &
our choice \\
\bottomrule
\end{tabular}\par\nointerlineskip
}

\end{table*}

Slicing introduces another correctness constraint. The
original barrier expected one arrival per instruction in the
group, implicitly assuming that instructions in the same
group execute concurrently on different SMs. After slicing,
several slices in one group may execute serially on the same
SM. If slice 1 waits for a signal from slice 2 and slice 2
cannot run before slice 1 completes, they deadlock. We
instead \textbf{count only producers that actually signal},
so the expected count is independent of slicing and SM
placement. If the expected count is too low, consumers can
pass the barrier early and read data before it is fully
written. An error can change acceptance length or candidate
hit rate without changing the final output only if it is
confined to draft predictions and target verification and
state commits remain correct. Output checks therefore cannot
replace checks on producer counts and synchronization
dependencies.

In the final layout, the draft-side work placed into
windows---glue and 4 candidate chains (3 steps
each)---amounts to 36 groups, sliced into 4587 slices,
chained in dependency order along the 28 layers, and uses 55
of the 57 insertion points: the cells of one layer cannot
hold one wide-operator group (rule ②), so draft slices are
spread across W1, W2, and SM147 of almost every layer
instead of being concentrated in a few layers. Figure 5
compares the layout before and after splitting, taking the
first draft step d0 as an example.

\begin{figure*}[tb]\centering\includegraphics[width=\textwidth,height=0.46\textheight,keepaspectratio]{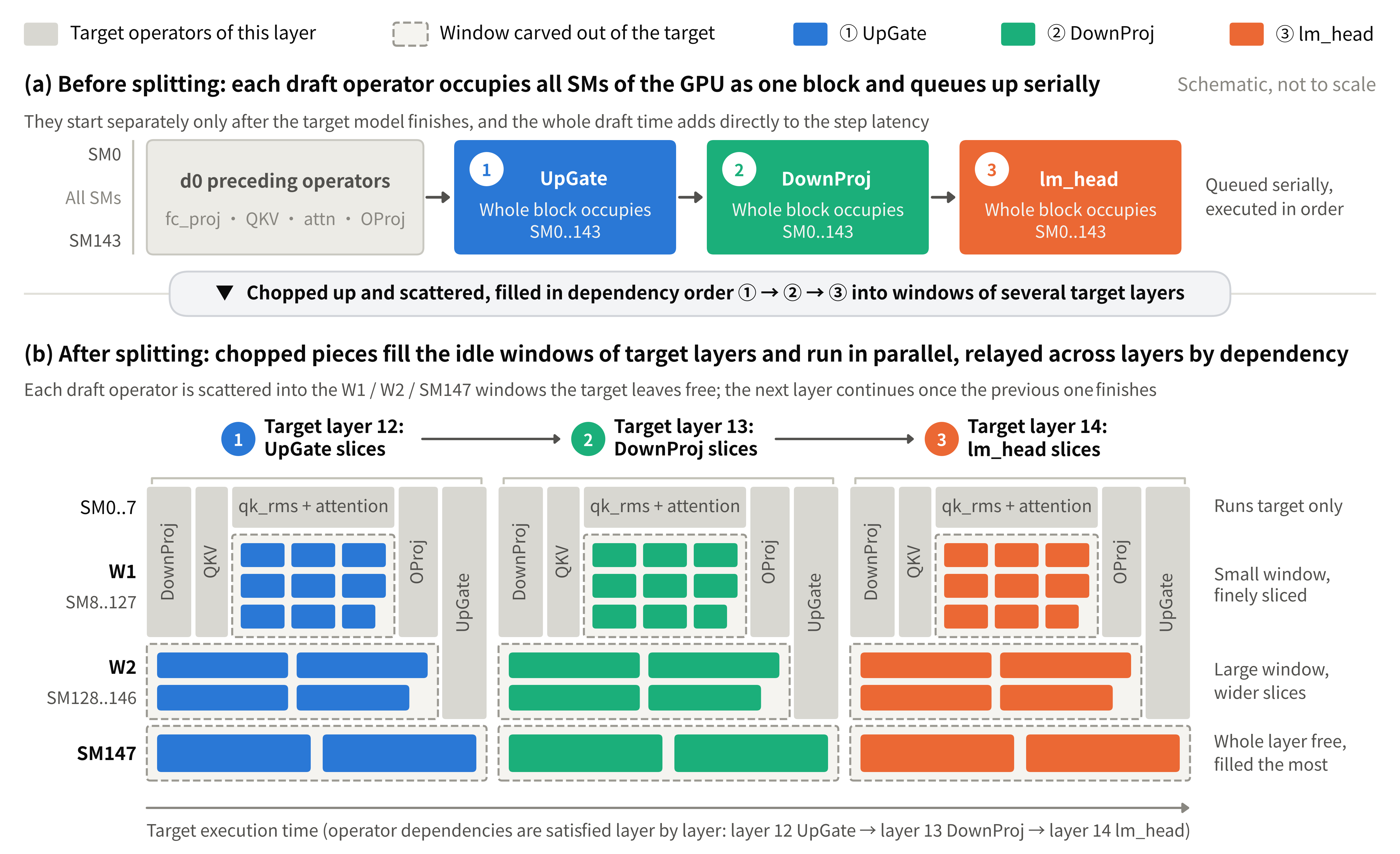}\par\vskip5pt
\begin{minipage}{\textwidth}\small\noindent\textbf{Figure 5: Placement of draft-side work on the SMs before and after splitting (using three consecutive operators of d0 as an example; schematic, not to scale)}\par\smallskip\noindent

(a) Before splitting: the draft operators (taking ① UpGate →
② DownProj → ③ lm\_head as an example) occupy SM0..143 as
whole blocks (the default width on the draft side is 144
SMs) and execute serially in turn; they must be launched
separately after the target model finishes running. (b)
After splitting: the operators are sliced up and scattered,
and in dependency order ① → ② → ③ they are filled
respectively into the W1, W2, and SM147 windows left out by
target layers 12, 13, and 14, executing in parallel with the
target; the larger the window, the more compute blocks a
single slice can hold.

\end{minipage}\end{figure*}

\hypertarget{step-four-choosing-the-optimum-by-measurement}{%
\subsubsection{4.2.4 Step four: choosing the optimum by
measurement}\label{step-four-choosing-the-optimum-by-measurement}}

The first three steps give the structure---where the windows
are, how large the slices are cut, and where each slice is
placed; but these values cannot be inferred from the
performance of running the target or the draft alone, and
must be chosen by the whole-step time when the two models
run together. The interference of co-execution is not
additive: a configuration that is faster when run alone is
often slower in co-execution; the formulas and rules only
narrow the candidates to a reasonable range, and the final
configuration is selected by paired measurement.

\textbf{Widths that are best in isolation are no longer best
after fusion.} Changing a target operator to a width that is
faster in isolation can make the entire fused launch slower
(Table 5):

\par\addvspace{5pt}\noindent\begin{minipage}{\columnwidth}\setlength{\parskip}{0pt}
\PaperTableTitle{Table 5: Changes in target-only and fused runtimes
at operators' standalone-optimal widths}
\noindent\begin{minipage}{\columnwidth}\centering\footnotesize\setlength{\tabcolsep}{3pt}
\adjustbox{max width=\linewidth}{\begin{tabular}{@{}
  >{\raggedright\arraybackslash}p{\dimexpr(\columnwidth-4\tabcolsep)*4391/10000\relax}
  >{\raggedright\arraybackslash}p{\dimexpr(\columnwidth-4\tabcolsep)*1755/10000\relax}
  >{\raggedright\arraybackslash}p{\dimexpr(\columnwidth-4\tabcolsep)*3555/10000\relax}@{}}\toprule\noalign{}
\begin{minipage}[b]{\linewidth}\raggedright
Change (relative to the final configuration)
\end{minipage} & \begin{minipage}[b]{\linewidth}\raggedright
Target run alone
\end{minipage} & \begin{minipage}[b]{\linewidth}\raggedright
Co-execution
\end{minipage} \\
\midrule\noalign{}
qk\_rms widened from 8 to 48 SMs & Slightly faster & Slower,
by about 0.7 times the speedup in the former \\
DownProj from 36 to 48 SMs per segment (108 → 144 across 3
segments) & Slightly faster & Slower by about 24 times the
standalone improvement \\
\bottomrule
\end{tabular}}
\end{minipage}
\end{minipage}\par\addvspace{6pt}

The reason lies in the windows: after qk\_rms is widened it
occupies SM8..47, W1 on these SMs becomes shorter and can no
longer hold the smallest draft slice; after DownProj spreads
to SM128 and above, W2 is almost entirely consumed. So the
width cannot be set by the performance of running the target
alone; it must follow the whole-step time of co-execution. A
performance model can estimate the cost, but the
configuration ranking it gives is not enough to replace
measurement. Conjugate Compilation {[}9{]} observed a
similar phenomenon when the two models execute together:
optimizing one kernel alone does not necessarily make the
two models run faster together.

The per-slice costs of slicing, a and b, are calibrated per
group on this model and must be re-measured when the model
changes; the values in the placement rules (wide operators
filling a whole layer, small groups taking W2 first, etc.)
are also subject to measurement. ``Formulas set the bounds,
measurement selects the best'' is the principle shared by
all the values in the first three steps: the cost can be
estimated, but the optimum still has to be measured.

\hypertarget{critical-path-decoupling-reducing-the-targets-waiting-on-inserted-work}{%
\subsection{4.3 Critical-Path Decoupling: Reducing the
Target's Waiting on Inserted
Work}\label{critical-path-decoupling-reducing-the-targets-waiting-on-inserted-work}}

Once the work is placed in windows, the inserted work still
slows the target: with this section's changes turned off, a
hit launch is 10.7\% slower than running the target alone.
The reason is that the inserted instructions followed the
style of the standalone draft kernel: there, the next
instruction on an SM is also a draft instruction, so a
slower epilogue does not matter; inside a window, the next
instruction is often a target instruction, and that target
instruction may be on the critical path.

There are three types of overhead (Table 6):

\begin{table*}[tbp]\centering\setlength{\parskip}{0pt}
\PaperTableTitle{Table 6: Three sources of overhead after placing
slices in windows}
{\footnotesize\setlength{\tabcolsep}{3pt}\setlength{\parskip}{0pt}\offinterlineskip
\noindent\begin{tabular}{@{}
  >{\raggedright\arraybackslash}p{\dimexpr(\textwidth-4\tabcolsep)*1755/10000\relax}
  >{\raggedright\arraybackslash}p{\dimexpr(\textwidth-4\tabcolsep)*5641/10000\relax}
  >{\raggedright\arraybackslash}p{\dimexpr(\textwidth-4\tabcolsep)*2305/10000\relax}@{}}\toprule\noalign{}
\begin{minipage}[b]{\linewidth}\raggedright
Overhead source
\end{minipage} & \begin{minipage}[b]{\linewidth}\raggedright
Relation to the criterion
\end{minipage} & \begin{minipage}[b]{\linewidth}\raggedright
Fix
\end{minipage} \\
\midrule\noalign{}

I1 epilogue holds the SM & After a slice finishes computing,
it still has to write back, fence, and signal, and it keeps
holding a shared memory page, so the next target instruction
cannot start & Shorten the epilogue \\

I2 Small critical-path steps are placed on the wrong SMs &
The fold, verdict, and RMS producers (SMs that signal RMS
completion) are themselves on the critical path. Placing
them on SMs that must execute target instructions or start
last creates an E = R case & Apply the same criterion: use
SMs that do not run target work or are ready first \\

I3 shared memory queue & The criterion only governs
scheduling delays; the inserted work reading weights and the
target attention reading KV share the L2/HBM queue &
Placement cannot fix this; it can only be measured \\
\bottomrule
\end{tabular}\par\nointerlineskip
}
\end{table*}

This leads to a practical consequence: \textbf{Speeding up
inserted work only helps if it shortens something the target
is waiting for.} The next target operator starts when the SM
responsible for ending the wait is ready. Finishing a slice
earlier can simply leave its SM waiting longer. We therefore
choose changes by asking what the target is waiting for
rather than which inserted work is slow (Table 7):

\begin{table}[!tb]\centering\footnotesize\setlength{\tabcolsep}{3pt}\parskip=0pt
\PaperTableTitle{Table 7: Four critical-path decoupling changes,
organized by what the target waits for}
\adjustbox{max width=\linewidth}{\begin{tabular}{@{}
  >{\raggedright\arraybackslash}p{\dimexpr(\columnwidth-4\tabcolsep)*1755/10000\relax}
  >{\raggedright\arraybackslash}p{\dimexpr(\columnwidth-4\tabcolsep)*2970/10000\relax}
  >{\raggedright\arraybackslash}p{\dimexpr(\columnwidth-4\tabcolsep)*4975/10000\relax}@{}}\toprule\noalign{}
\begin{minipage}[b]{\linewidth}\raggedright
What the target is waiting for
\end{minipage} & \begin{minipage}[b]{\linewidth}\raggedright
Change
\end{minipage} & \begin{minipage}[b]{\linewidth}\raggedright
Why it works
\end{minipage} \\
\midrule\noalign{}
Waiting for the summary (I2) & Pin the fold of each draft
step to SM147, which runs no target instructions, and have
it read only a single value pre-summarized with an atomic
max & SM147 has no target instructions in the entire layer,
so the fold's start is no longer blocked; the top-K results
of each slice are merged atomically as they are written, so
the fold's input is complete as soon as the last slice
finishes writing, with no need to read the full set and
compare \\
Waiting for the signal (I2) & Merge the verdict into the
write-out stage of lm\_head and remove the separate verdict
instruction & The lm\_head slice that finishes last computes
the verdict along the way; the verdict lands exactly at the
earliest moment when all information has been written,
saving the separate instruction's queuing and its two read
hops \\
Waiting for the epilogue (I1) & The draft lm\_head performs
a fence only once, after the last block is written & The
outputs of intermediate slices go only through the atomic
merge path, whose order is guaranteed by the atomic
operations, so no per-slice fence is needed; the epilogue
goes from once per slice to once over the whole run, and the
next target instruction waits correspondingly less \\
Waiting for the signal (I2) & Move the RMS producer to the
SM that is in place earliest & When a wait ends is
determined by the SM that ends it --- placing it on the SM
that starts earliest makes the wait end earliest \\
\bottomrule
\end{tabular}}
\end{table}

The four changes are just three techniques --- moving the SM
that ends a wait to an earlier or dedicated position (fold,
RMS producer), eliminating the extra hops before a signal is
produced (verdict merged into write-out), and cutting the
epilogue short (a single fence); each technique is a direct
application of the criterion above.

Adding these four items back level by level on the final
configuration, all 4 rounds decrease at every level, and the
insertion overhead of a hit launch drops from 10.7\% of the
target-alone launch to 1.8\%. These changes are routine GPU
engineering; what this section explains is where to change.

To analyze the remaining 1.8\% insertion overhead, we
distinguish between later arrival of target critical-path
instructions and longer execution of those instructions.
Draft slice times cannot simply be added: spinning on an
upstream dependency overlaps execution of preceding slices
and must not be counted twice. After correcting clock
offsets on each SM, the changes in arrival time of target
critical-path instructions are within measurement noise.
Execution time increases mainly during attention's KV reads.
This is consistent with memory contention (I3) between draft
weight reads and target KV reads sharing L2/HBM. Such
effects can accumulate over 28 layers, but the observations
do not establish that contention accounts for all the
remaining overhead. To test the effect, one could stagger
the two kinds of memory accesses without changing the rest
of the schedule and compare attention execution time and
overall step time.

\hypertarget{parameterized-scheduling-for-model-transfer}{%
\subsection{4.4 Parameterized Scheduling for Model
Transfer}\label{parameterized-scheduling-for-model-transfer}}

The scheduling method applies to a target model with
grouped-query attention (GQA) and a single-layer EAGLE3
draft. Within this structural class, the path pre-layout,
insertion criterion, slicing and placement correctness
constraints, and critical-path decoupling in §4.1--§4.3 are
reusable design elements for model transfer. A declarative
configuration describes the model structure, including the
hidden dimension, attention and KV head counts, vocabulary
size, and the target-layer indices read by the draft. On a
new model, the window capacities and slice cost coefficients
a and b still need recalibration; each target operator's SM
width and the draft slice layout must be optimized by
running the target and draft together. Our measurements
cover only the business fine-tuned and open-source
Qwen3-1.7B weights; they do not establish results for other
architectures or guarantee performance after transfer.

The results are produced in the following seven steps:

\begin{itemize}
\tightlist
\item
  ① Pre-layout paths and input packets (§4.1): Use the
  speculative step length K in the declaration to queue a
  skippable fallback chain at the tail and prepare next-step
  input packet templates for the K + 1 stopping positions.
\item
  ② Measure the target's waits and their driving sources
  (§4.2.1): Run the target model alone, measure the wait
  duration on every SM in each layer, and record which SM's
  completion signal releases each wait.
\item
  ③ Narrow the target's SM width to carve out windows
  (§4.2.1): Determine the number of SMs each target operator
  occupies, and moderately narrow the target parallelism to
  carve out available time windows (the method is given
  below).
\item
  ④ Calibrate the draft slicing parameters and costs
  (§4.2.2): Calibrate the number of slice blocks and the
  number of segments of each draft operator, as well as the
  per-slice cost coefficients a and b.
\item
  ⑤ Solve the constraints to place the draft slices
  (§4.2.3): Put the draft slices into the available windows
  while satisfying three correctness constraints: dependency
  order, same-cell placement of reduction segments, and
  producer counts.
\item
  ⑥ Joint validation and closed-loop fallback (§4.2.4):
  Co-execute the target and the draft, correct timestamps SM
  by SM, and check whether the target's critical path is
  delayed; if the total time of a single step increases, go
  back to step ③ to adjust the operators' SM widths, or back
  to step ⑤ to re-adjust the slice placement.
\item
  ⑦ Remove the target's wait dependencies (§4.3): Based on
  the specific events the target currently waits for, remove
  the target's waits on the inserted draft work one by one.
\end{itemize}

Step ③ determines the SM width at three levels, each
searching only within the range provided by the preceding
one. The first level imposes structural constraints without
measurement. An operator cannot use more SMs than it has
output blocks, and fixed numbers of SMs are reserved for W2
and the long window. For example, on the B200 with 148 SMs,
OProj and lm\_head may use at most 128 SMs, UpGate at most
147 SMs, and DownProj's width per segment times its segment
count may not exceed 128. At the second level, the
sweet-spot formula (§4.2.1) defines a candidate range for
each operator. For example, with 256 QKV output blocks, the
candidate range is 128 to 148 SMs. The third level uses
paired measurements with the models running together: two
configurations are interleaved in the same session, and the
incumbent is replaced only if the gain exceeds measurement
noise. This level determines the final width because the
formula estimates cost but cannot reliably rank actual
runtimes; for example, UpGate is faster at greater widths in
our measurements.

Each stage includes correctness checks. For a slice
borrowing a wait window, first check that other SMs can end
the wait independently, then check that any local delay fits
the downstream slack. Placement must also satisfy the three
correctness constraints above. Before running, verify the
bandwidth budget: in each window, combined traffic for
target KV reads and draft weight reads must not exceed a
specified fraction of measured bandwidth. After the search,
check output agreement against Hugging Face's BF16 greedy
outputs. Count prompts for which the first 60 tokens match
exactly, using at least 16 of 32 HumanEval prompts as the
regression threshold. Different reduction orders can change
BF16 values, so each configuration, including the comparison
systems, matches the reference exactly on only a subset of
prompts. This check detects systematic output errors and
does not establish bitwise agreement.

\hypertarget{evaluation}{%
\section{5 Evaluation}\label{evaluation}}

\hypertarget{setup}{%
\subsection{5.1 Setup}\label{setup}}

\par\addvspace{5pt}\noindent\begin{minipage}{\columnwidth}\setlength{\parskip}{0pt}
\PaperTableTitle{Table 8: Experimental hardware, software, and
evaluation settings}
{\fontsize{8pt}{9pt}\selectfont\renewcommand{\arraystretch}{1.0}\setlength{\tabcolsep}{3pt}\setlength{\parskip}{0pt}\offinterlineskip
\noindent\begin{tabular}{@{}
  >{\raggedright\arraybackslash}p{\dimexpr(\columnwidth-2\tabcolsep)*2350/10000\relax}
  >{\raggedright\arraybackslash}p{\dimexpr(\columnwidth-2\tabcolsep)*7350/10000\relax}@{}}\toprule\noalign{}
\begin{minipage}[b]{\linewidth}\raggedright
Item
\end{minipage} & \begin{minipage}[b]{\linewidth}\raggedright
Setting
\end{minipage} \\
\midrule\noalign{}

Hardware & 1 × NVIDIA B200 (148 SM)\textsuperscript{a}; before each run we
confirm that the GPU in use has no other processes; clocks
are not locked \\

Model & The target is Qwen3-1.7B {[}15{]} (28 layers, 8 KV
heads), with two sets of weights: the ad-title rewriting
business fine-tuned version (main experiments) and the
open-source original; each is paired with a single-layer
EAGLE3 draft with a draft vocabulary of 32000, and the
comparison systems and Spec-MK use the same weights \\

Decoding settings & Batch 1, greedy decoding. At each step,
the target verifies one sequence of K = 3 draft tokens.
Spec-MK's pre-generated candidate chains are only available
for selection in the next step \\

Numerical precision & bf16 \\

Workloads & 32 business title-rewriting prompts (mean 160
tokens; data not public), plus the first 32 prompts from
HumanEval and the first 32 from GSM8K, both public
benchmarks. The business model takes bare prompts (means 135
/ 61 tokens), and the open-source model uses the default
chat template with thinking disabled (means 158 / 84
tokens). Each request generates 64 tokens \\

Comparison systems & SGLang EAGLE3 {[}13{]}, vLLM EAGLE3
{[}14{]} (same weights, same K), and the serial MK baseline
(a serial pipeline in which the target and the draft each
run the MegaKernel once and the verdict is taken on the host
side, corresponding to Figure 1(a)) \\

Software versions & SGLang 0.5.20, vLLM 0.31.0 \\

Measurement & End-to-end latency for a request is measured
from submission to the return of the 64th output token,
including input prefill and decoding. Total elapsed time is
divided by 64 to obtain end-to-end latency amortized per
output token. Each comparison is run for 4 interleaved
rounds on the same GPU, and the results are averaged. \\
\bottomrule
\end{tabular}\par\nointerlineskip
}
\par\vspace{2pt}{\footnotesize\raggedright\textsuperscript{a}\,The experiments were run on a cloud-hosted server with an NVIDIA B200 GPU.\par}
\end{minipage}\par\addvspace{6pt}

\hypertarget{end-to-end-latency}{%
\subsection{5.2 End-to-end
Latency}\label{end-to-end-latency}}

\begin{figure*}[tb]\centering\includegraphics[width=\textwidth,height=0.46\textheight,keepaspectratio]{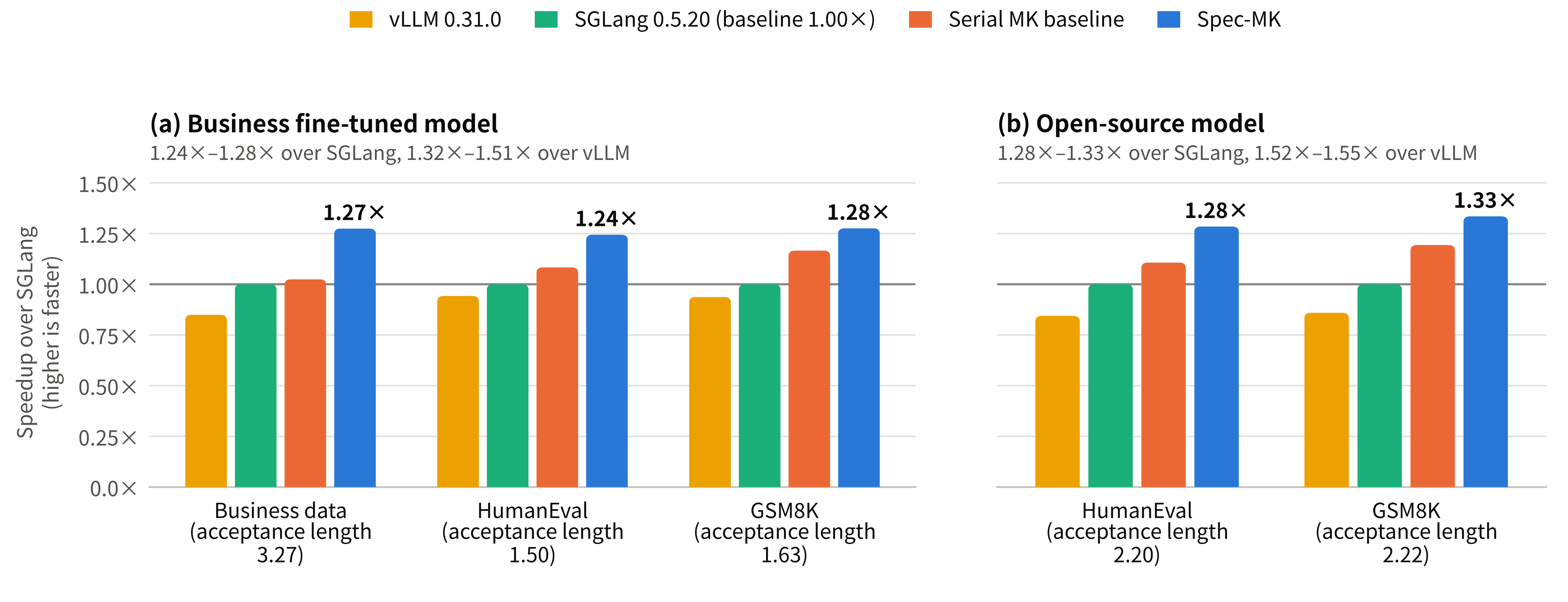}\par\vskip5pt
\begin{minipage}{\textwidth}\small\noindent\textbf{Figure 6: End-to-end speedup of the two models on five workloads (relative to SGLang 0.5.20 = 1.00×; higher is faster; average of 4 rounds)}\par\smallskip\noindent

\end{minipage}\end{figure*}

Table 9 summarizes relative end-to-end speedups for the two
target models (business fine-tuned and open-source) on the
business dataset and two public benchmarks (HumanEval and
GSM8K). The baseline for each scenario is SGLang = 1.00×,
higher is faster, and values are averaged over 4 interleaved
rounds. Spec-MK's speedup over vLLM is listed separately.

\begin{table*}[!tbp]\centering\footnotesize\setlength{\tabcolsep}{3pt}
\PaperTableTitle{Table 9: Relative end-to-end speedups and acceptance
lengths for two target models on five workloads
(same-scenario SGLang = 1.00×; average of 4 interleaved
rounds)}
\begin{tabular}{@{}
  >{\raggedright\arraybackslash}p{\dimexpr(\textwidth-12\tabcolsep)*3910/10000\relax}
  >{\raggedright\arraybackslash}p{\dimexpr(\textwidth-12\tabcolsep)*728/10000\relax}
  >{\raggedright\arraybackslash}p{\dimexpr(\textwidth-12\tabcolsep)*790/10000\relax}
  >{\raggedright\arraybackslash}p{\dimexpr(\textwidth-12\tabcolsep)*1085/10000\relax}
  >{\raggedright\arraybackslash}p{\dimexpr(\textwidth-12\tabcolsep)*889/10000\relax}
  >{\raggedright\arraybackslash}p{\dimexpr(\textwidth-12\tabcolsep)*728/10000\relax}
  >{\raggedright\arraybackslash}p{\dimexpr(\textwidth-12\tabcolsep)*1569/10000\relax}@{}}\toprule\noalign{}
\begin{minipage}[b]{\linewidth}\raggedright
Model and workload
\end{minipage} & \begin{minipage}[b]{\linewidth}\raggedright
vLLM
\end{minipage} & \begin{minipage}[b]{\linewidth}\raggedright
SGLang
\end{minipage} & \begin{minipage}[b]{\linewidth}\raggedright
Serial MK
\end{minipage} & \begin{minipage}[b]{\linewidth}\raggedright
Spec-MK
\end{minipage} & \begin{minipage}[b]{\linewidth}\raggedright
Spec-MK vs vLLM
\end{minipage} & \begin{minipage}[b]{\linewidth}\raggedright
Acceptance length (SGL / MK)
\end{minipage} \\
\midrule\noalign{}
Business model + business data & 0.85× & 1.00× & 1.02× &
1.27× & 1.51× & 3.44 / 3.27 \\
Business model + HumanEval & 0.94× & 1.00× & 1.08× &
1.24× & 1.32× & 1.51 / 1.50 \\
Business model + GSM8K & 0.94× & 1.00× & 1.17× &
1.28× & 1.36× & 1.61 / 1.63 \\
Open-source model + HumanEval & 0.84× & 1.00× & 1.11× &
1.28× & 1.52× & 2.34 / 2.20 \\
Open-source model + GSM8K & 0.86× & 1.00× & 1.19× &
1.33× & 1.55× & 2.40 / 2.22 \\
\bottomrule
\end{tabular}
\end{table*}

\textbf{Results across models, engines, and datasets.} On
the business fine-tuned model, Spec-MK achieves
1.24×--1.28× over SGLang on the same GPU with the
same draft and 1.32×--1.51× over vLLM across
datasets. On the open-source model, it achieves
1.28×--1.33× over SGLang and 1.52×--1.55×
over vLLM. On the business dataset (first row), Spec-MK
achieves 1.27× over SGLang and 1.51× over
vLLM. The serial MegaKernel baseline (one MegaKernel each
for target and draft, with a host verdict in between)
achieves 1.02× over SGLang. Fused parallelism then
gives a further 1.24× speedup (see §5.3 for the
step-by-step ablation). Even when using the business draft
directly on the public datasets reduces acceptance length to
1.50--1.63, Spec-MK maintains a 1.24×--1.28×
speedup over SGLang, indicating that the end-to-end gains
come mainly from instruction pre-layout and window filling
rather than depending on high acceptance length. In Table 9,
Spec-MK's acceptance length is slightly lower than SGLang's
in some scenarios. Candidate chains are drafted before the
verdict, when higher-layer target features are not yet
available and must be replaced by draft outputs, reducing
draft quality. With candidate chains disabled, the
acceptance-length difference between the two systems is
within 0.05 on each of the four public workloads.

\textbf{The benefit boundary of the candidate chain:} We
also measured, in all five scenarios, the configuration with
the candidate chain disabled (keeping only glue into the
window and host pipelining). On the business data, where the
candidate-chain hit rate is high (73.7\%), enabling the
candidate chain brings a 1.06× net speedup; on the
four open-source workloads, the candidate-chain hit rate
drops to 10.9\%--42.7\%, and the candidate chain's window
occupancy and acceptance-length loss cannot be offset by the
time saved by hits, so enabling the candidate chain yields
only 0.95×--0.98× relative to disabling it (with
the candidate chain disabled, the speedup over SGLang
further reaches 1.30×--1.42×). Therefore, whether
to enable the candidate chain depends on the hit rate of the
target workload, and in low-hit-rate scenarios disabling the
candidate chain is better.

\hypertarget{ablation-study}{%
\subsection{5.3 Ablation Study}\label{ablation-study}}

This section runs an ablation on the business fine-tuned
model and the business dataset by adding the three major
dimensions of the methodology step by step: starting from
SGLang EAGLE3 and the serial MK (the target and the draft
each run the MegaKernel once, with the verdict on the host
side), we add \textbf{instruction pre-layout and in-kernel
verdict (§4.1)}, \textbf{carving out windows, slice
placement and critical-path decoupling (§4.2--§4.3)}, and
\textbf{candidate-chain draft parallelism (i.e., the full
Spec-MK configuration)}. All configurations come from the
same source tree and are run for 4 interleaved rounds in the
same session on the same GPU and averaged.

\begin{itemize}
\tightlist
\item
  \textbf{Breakdown of gains on the business model:}
\end{itemize}

\begin{figure*}[tb]\centering\includegraphics[width=\textwidth,height=0.46\textheight,keepaspectratio]{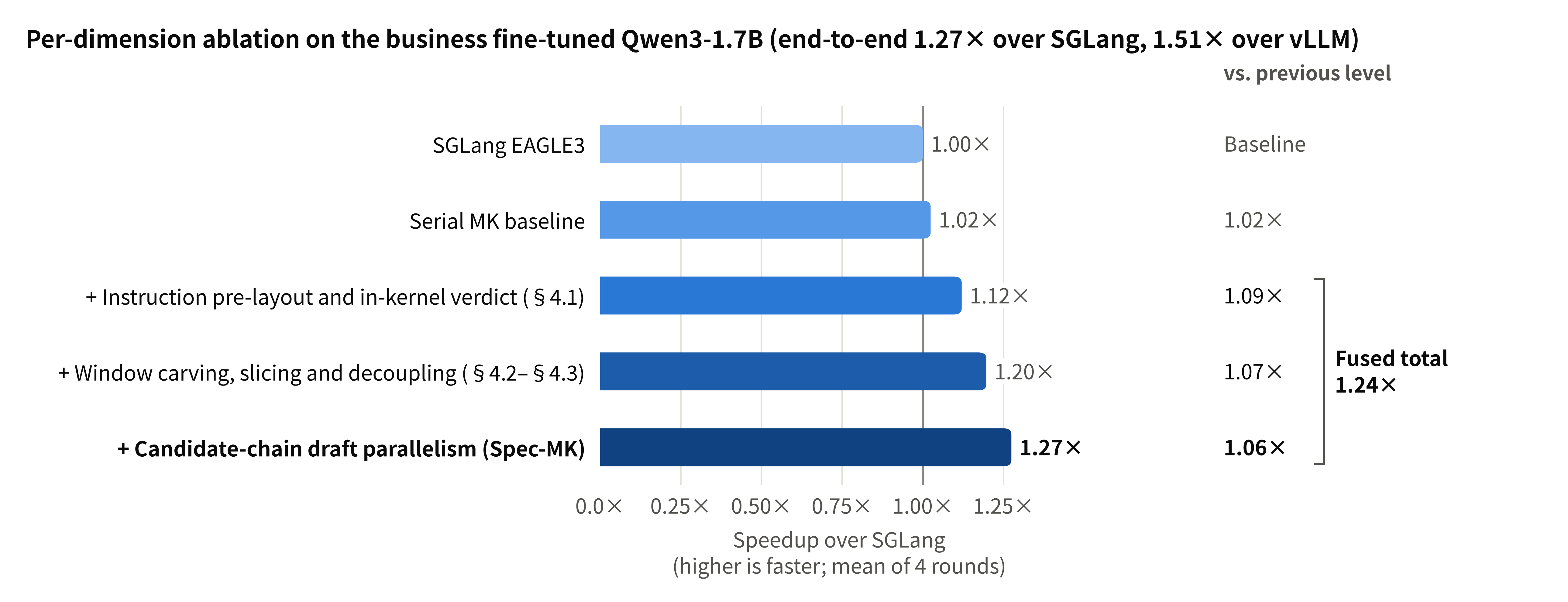}\par\vskip5pt
\begin{minipage}{\textwidth}\small\noindent\textbf{Figure 7: Per-dimension ablation on the business fine-tuned Qwen3-1.7B (speedup relative to SGLang; larger is faster; average of 4 rounds)}\par\smallskip\noindent

\end{minipage}\end{figure*}

\par\addvspace{5pt}\noindent\begin{minipage}{\columnwidth}\setlength{\parskip}{0pt}
\PaperTableTitle{Table 10: Per-dimension ablation on the business
fine-tuned model and business dataset}
\noindent\begin{minipage}{\columnwidth}\centering\footnotesize\setlength{\tabcolsep}{3pt}
\adjustbox{max width=\linewidth}{\begin{tabular}{@{}
  >{\raggedright\arraybackslash}p{\dimexpr(\columnwidth-4\tabcolsep)*6411/10000\relax}
  >{\raggedright\arraybackslash}p{\dimexpr(\columnwidth-4\tabcolsep)*1755/10000\relax}
  >{\raggedright\arraybackslash}p{\dimexpr(\columnwidth-4\tabcolsep)*1536/10000\relax}@{}}\toprule\noalign{}
\begin{minipage}[b]{\linewidth}\raggedright
Stage
\end{minipage} & \begin{minipage}[b]{\linewidth}\raggedright
vs previous level
\end{minipage} & \begin{minipage}[b]{\linewidth}\raggedright
Speedup vs SGLang
\end{minipage} \\
\midrule\noalign{}
SGLang EAGLE3 & --- & 1.00× \\
Serial MK baseline & 1.02× & 1.02× \\
+ instruction pre-layout and in-kernel verdict (§4.1) &
1.09× & 1.12× \\
+ window carving, slicing and decoupling (§4.2--§4.3) &
1.07× & 1.20× \\
\textbf{+ candidate-chain draft parallelism (full Spec-MK)}
& 1.06× & 1.27× \\
\bottomrule
\end{tabular}}
\end{minipage}
\end{minipage}\par\addvspace{6pt}

\begin{itemize}
\tightlist
\item
  \textbf{Breakdown of gains across models, engines, and
  workloads:} Table 11 extends the ablation of the three
  fusion dimensions to all five scenarios and compares
  against both baseline engines, SGLang and vLLM. Each
  scenario reports the average of 4 rounds in the same
  session on the same GPU. The three-stage fusion breakdown
  for the four public workloads and the vLLM comparison on
  the business data were measured in separate sessions, each
  with 4 interleaved rounds. The maximum deviation between
  cross-session products and end-to-end ratios is 3.3\%.
\end{itemize}

\begin{table*}[!tbp]\centering\footnotesize\setlength{\tabcolsep}{3pt}
\PaperTableTitle{Table 11: Breakdown of gains from the three fusion
dimensions in five scenarios (average of 4 rounds on the
same GPU in the same session per scenario)}
\begin{tabular}{@{}
  >{\raggedright\arraybackslash}p{\dimexpr(\textwidth-14\tabcolsep)*2837/10000\relax}
  >{\raggedright\arraybackslash}p{\dimexpr(\textwidth-14\tabcolsep)*691/10000\relax}
  >{\raggedright\arraybackslash}p{\dimexpr(\textwidth-14\tabcolsep)*691/10000\relax}
  >{\raggedright\arraybackslash}p{\dimexpr(\textwidth-14\tabcolsep)*1085/10000\relax}
  >{\raggedright\arraybackslash}p{\dimexpr(\textwidth-14\tabcolsep)*986/10000\relax}
  >{\raggedright\arraybackslash}p{\dimexpr(\textwidth-14\tabcolsep)*1085/10000\relax}
  >{\raggedright\arraybackslash}p{\dimexpr(\textwidth-14\tabcolsep)*691/10000\relax}
  >{\raggedright\arraybackslash}p{\dimexpr(\textwidth-14\tabcolsep)*1633/10000\relax}@{}}\toprule\noalign{}
\begin{minipage}[b]{\linewidth}\raggedright
Scenario
\end{minipage} & \begin{minipage}[b]{\linewidth}\raggedright
Serial MK vs SGLang
\end{minipage} & \begin{minipage}[b]{\linewidth}\raggedright
Serial MK vs vLLM
\end{minipage} & \begin{minipage}[b]{\linewidth}\raggedright
+ instruction pre-layout (§4.1)
\end{minipage} & \begin{minipage}[b]{\linewidth}\raggedright
+ window carving and decoupling (§4.2--§4.3)
\end{minipage} & \begin{minipage}[b]{\linewidth}\raggedright
+ candidate-chain parallelism
\end{minipage} & \begin{minipage}[b]{\linewidth}\raggedright
Total fused speedup (vs serial MK)
\end{minipage} & \begin{minipage}[b]{\linewidth}\raggedright
End-to-end (vs SGLang / vLLM)
\end{minipage} \\
\midrule\noalign{}
Business model + business data & 1.02× & 1.18× &
1.09× & 1.07× & 1.06× &
1.24× & 1.27× / 1.51× \\
Business model + HumanEval & 1.08× & 1.15× & 1.10×
& 1.09× & 0.97× & 1.16× & 1.24× /
1.32× \\
Business model + GSM8K & 1.17× & 1.24× & 1.07× &
1.10× & 0.96× & 1.13× & 1.28× /
1.36× \\
Open-source model + HumanEval & 1.11× & 1.31× &
1.10× & 1.09× & 0.98× & 1.17× &
1.28× / 1.52× \\
Open-source model + GSM8K & 1.19× & 1.39× & 1.09× &
1.08× & 0.95× & 1.12× & 1.33× /
1.55× \\
\bottomrule
\end{tabular}
\end{table*}

This reveals two cross-scenario patterns:

\begin{itemize}
\tightlist
\item
  \textbf{The serial MK speedup over vLLM is higher than its
  speedup over SGLang}: For short decoding at batch 1, the
  serial MK achieves 1.15×--1.39× over vLLM (versus
  1.02×--1.19× over SGLang). The later stages all
  start from the serial MK; with fused parallelism,
  end-to-end speedups over vLLM reach 1.32×--1.55×.
\item
  \textbf{Pre-layout and window decoupling are highly stable
  across scenarios, and the fluctuation is concentrated in
  the candidate chain}: across the five scenarios,
  ``instruction pre-layout (§4.1)'' consistently contributes
  1.07×--1.10×, and ``window carving and decoupling
  (§4.2--§4.3)'' consistently contributes
  1.07×--1.10×; the two together stay stable at
  1.17×--1.20×, almost unaffected by switching
  model weights and datasets. The candidate chain, by
  contrast, splits by hit rate --- it brings a
  1.06× net speedup on the high-hit-rate business
  data, but only 0.95×--0.98× on the low-hit-rate
  open-source workloads.
\end{itemize}

\hypertarget{conclusion}{%
\section{6 Conclusion}\label{conclusion}}

Spec-MK fuses the core computation of each speculative step
into one persistent MegaKernel launch, running the draft and
target together on one GPU for one request. Its three
designs address different problems. Instruction pre-layout
queues a skippable fallback chain and prepares input packets
by stopping position. The GPU decides whether to run the
fallback, and the host prepares the packets ahead of time
and launches the next MegaKernel after reading the verdict.
Window creation and slicing narrow target operators to
create windows, then place draft slices based on which SMs
end the wait and how much slack remains downstream.
Critical-path decoupling removes waits on inserted work by
identifying what the target is waiting for. Together they
form a seven-step fusion method. Its scheduling steps can be
reused for a GQA target and a single-layer EAGLE3 draft;
window capacity and slice costs must be recalibrated, and
operator widths and slice layout must be chosen by measuring
the two models together. On one B200 (batch 1, chained K =
3), Spec-MK is faster than same-GPU, same-draft baselines
across five workloads on business fine-tuned and open-source
Qwen3-1.7B: 1.24×--1.33× over SGLang and 1.32×--1.55× over
vLLM. Instruction pre-layout and window decoupling
consistently contribute 1.17×--1.20× across scenarios. The
gain from SSD candidate chains depends on the hit rate: they
provide a 1.06× net speedup on the high-hit-rate business
data (73.7\%, §5.3), while disabling them is faster on the
low-hit-rate public workloads (10.9\%--42.7\%, §5.2).

Future work has three directions. First, we will extend the
current low-latency, single-request design to multi-request
batches (batch \textgreater{} 1), longer contexts, and
additional model and GPU architectures to further validate
the scheduling workflow in §4.4. Second, we will stagger
draft weight reads and target KV reads to test the effect of
shared memory contention on attention execution time. Third,
we will explore ways for candidate chains to access features
closer to the target's true distribution before the verdict
to improve parallelism gains on low-hit-rate workloads.

\FloatBarrier

\hypertarget{references}{%
\section{References}\label{references}}
\begingroup\small\setlength{\parskip}{1.2pt plus 0.1pt}

{[}1{]} Y. Leviathan, M. Kalman, Y. Matias. Fast Inference
from Transformers via Speculative Decoding. ICML 2023.

{[}2{]} C. Chen et al.~Accelerating Large Language Model
Decoding with Speculative Sampling. arXiv:2302.01318, 2023.

{[}3{]} Y. Li, F. Wei, C. Zhang, H. Zhang. EAGLE-3: Scaling
up Inference Acceleration of Large Language Models via
Training-Time Test. NeurIPS 2025. arXiv:2503.01840.

{[}4{]} B. Spector et al.~ThunderKittens: Simple, Fast, and
Adorable AI Kernels. ICLR 2025.

{[}5{]} B. Spector et al.~Look Ma, No Bubbles! Designing a
Low-Latency Megakernel for Llama-1B. Hazy Research Blog
2025.

{[}6{]} H. Jin et al.~Event Tensor: A Unified Abstraction
for Compiling Dynamic Megakernel. MLSys 2026.
arXiv:2604.13327.

{[}7{]} T. Kumar, T. Dao, A. May. Speculative Speculative
Decoding. ICLR 2026. arXiv:2603.03251.

{[}8{]} Z. Zhang et al.~SwiftSpec: Ultra-Low Latency LLM
Decoding by Scaling Asynchronous Speculative Decoding.
arXiv:2506.11309, 2025.

{[}9{]} A. S. Tang et al.~Conjugate Compilation:
Self-Improving Agentic Co-Compilation for Speculative
Decoding. arXiv:2610.25012, 2026.

{[}10{]} X. Cheng et al.~MPK: A Compiler and Runtime for
Mega-Kernelizing Tensor Programs. OSDI 2026.
arXiv:2512.22219.

{[}11{]} W. Dong et al.~Ada-MK: Adaptive MegaKernel
Optimization via Automated DAG-based Search for LLM
Inference. arXiv:2605.11581, 2026.

{[}12{]} J. E. Kelley Jr., M. R. Walker. Critical-Path
Planning and Scheduling. Eastern Joint Computer Conference,
1959.

{[}13{]} L. Zheng et al.~SGLang: Efficient Execution of
Structured Language Model Programs. NeurIPS 2024.

{[}14{]} W. Kwon et al.~Efficient Memory Management for
Large Language Model Serving with PagedAttention. SOSP 2023.

{[}15{]} Qwen Team. Qwen3 Technical Report.
arXiv:2505.09388, 2025.

{[}16{]} K. Zhu et al.~NanoFlow: Towards Optimal Large
Language Model Serving Throughput. OSDI 2025.

{[}17{]} A. K. Kamath et al.~POD-Attention: Unlocking Full
Prefill-Decode Overlap for Faster LLM Inference. ASPLOS
2025.

{[}18{]} S. Laine, T. Karras, T. Aila. Megakernels
Considered Harmful: Wavefront Path Tracing on GPUs. HPG
2013.

{[}19{]} K. Gupta, J. A. Stuart, J. D. Owens. A Study of
Persistent Threads Style GPU Programming for GPGPU
Workloads. InPar 2012.

{[}20{]} G. Diamos et al.~Persistent RNNs: Stashing
Recurrent Weights On-Chip. ICML 2016.

{[}21{]} Hazy Research. FlashMLA, Faster and Fused-er!
(ThunderMLA). Hazy Research Blog 2025.

{[}22{]} Hazy Research. We Bought the Whole GPU, So We're
Damn Well Going to Use the Whole GPU. Hazy Research Blog
2025.

{[}23{]} X. Qiang et al.~Understanding GPU Megakernels: Why
Residency Can Mislead. arXiv:2611.00495, 2026.

{[}24{]} X. Miao et al.~SpecInfer: Accelerating Generative
Large Language Model Serving with Tree-based Speculative
Inference and Verification. ASPLOS 2024. arXiv:2305.09781.

{[}25{]} T. Cai et al.~Medusa: Simple LLM Inference
Acceleration Framework with Multiple Decoding Heads. ICML
2024. arXiv:2401.10774.

{[}26{]} Y. Li, F. Wei, C. Zhang, H. Zhang. EAGLE:
Speculative Sampling Requires Rethinking Feature
Uncertainty. ICML 2024. arXiv:2401.15077.

{[}27{]} Y. Li, F. Wei, C. Zhang, H. Zhang. EAGLE-2: Faster
Inference of Language Models with Dynamic Draft Trees. EMNLP
2024. arXiv:2406.16858.

{[}28{]} DeepSeek-AI. DeepSeek-V3 Technical Report.
arXiv:2412.19437, 2024.

{[}29{]} A. Saxena. Prompt Lookup Decoding. GitHub, 2023.

{[}30{]} Y. Fu, P. Bailis, I. Stoica, H. Zhang. Break the
Sequential Dependency of LLM Inference Using Lookahead
Decoding. ICML 2024. arXiv:2402.02057.

{[}31{]} T. Liu et al.~PEARL: Parallel Speculative Decoding
with Adaptive Draft Length. ICLR 2025. arXiv:2408.11850.

\endgroup
\end{document}